\pdfoutput=1
\documentclass[11pt]{article}
\usepackage{subfig}
\usepackage{amssymb,amsmath,amsthm}
\usepackage{graphics,epsfig}
\usepackage{algorithmic}
\usepackage{algorithm}
\usepackage[margin=1 in]{geometry}

\usepackage{lipsum}
\usepackage{mathtools}
\usepackage{cuted}
\usepackage{hhline}
\usepackage{booktabs}
\usepackage{array}
\usepackage{placeins}
\usepackage[hidelinks]{hyperref}

\newtheorem{lem}{Lemma}[section]
\newtheorem{defs}[lem]{Definition}

\newtheorem{coro}[lem]{Corollary}
\newtheorem{thm}[lem]{Theorem}

\newtheorem{prop}[lem]{Proposition}

\theoremstyle{remark}
\newtheorem{rem}[lem]{Remark}

\makeatletter
\def\bstctlcite{\@ifnextchar[{\@bstctlcite}{\@bstctlcite[@auxout]}}
\def\@bstctlcite[#1]#2{\@bsphack
  \@for\@citeb:=#2\do{%
    \edef\@citeb{\expandafter\@firstofone\@citeb}%
    \if@filesw\immediate\write\csname #1\endcsname{\string\citation{\@citeb}}\fi}%
  \@esphack}
\makeatother

\makeatletter\@beginparpenalty=10000\makeatother

\newcommand{\Cmax}{C_{\max}}
\newcommand{\OPT}{\mathrm{OPT}}
\newcommand{\Aone}{\textup{(A1)}}
\newcommand{\Atwo}{\textup{(A2)}}

\newcommand{\CLP}{\textup{(CLP)}}

\newcommand{\DOM}{\textnormal{\textsc{Dom}}}
\newcommand{\HMLS}{\textnormal{\textsc{Hmls}}}
\newcommand{\LIST}{\textnormal{\textsc{List}}}
\newcommand{\DOMG}{\textnormal{\textsc{Dom}-G}}
\newcommand{\DOMGs}{\ensuremath{\textnormal{\textsc{Dom}-G}^*}}
\newcommand{\AVG}{\textnormal{\textsc{Avg}}}
\newcommand{\DOML}{\textnormal{\textsc{Dom}-L}}

\title{Approximation Algorithms for Scheduling Task Graphs on CPU/GPU Platforms: Sharper Bounds for Sequential and Moldable Tasks}
\author{Chi-Yeh~Chen 
\\ Department of Computer Science and Information
Engineering, \\ National Cheng Kung University, \\
Taiwan, ROC. \\
chency@mail.csie.ncku.edu.tw.}

\begin{document}
\bstctlcite{IEEEexample:BSTcontrol}

\maketitle
\begin{abstract}
We study makespan minimization for task graphs on hybrid platforms with $m$ identical CPUs and $k$ identical GPUs, where the processing time of a task depends arbitrarily on the type of processor that runs it. For sequential tasks, the best known approximation ratio is $5$ (Fagnon, Lucarelli and Rapine, Euro-Par 2024), and a conditional lower bound is $3$. We round the standard linear program with a rule that controls the load and the processing time of every task, weighting the two types differently. List scheduling then achieves a ratio $\rho(R)<5$, with $R=\max\{m,k\}/\min\{m,k\}$, which is $3$ for $R=1$ and strictly below the best previous bound for every $R>1$. Rounding with several time thresholds and keeping the best schedule, an averaging idea of Jansen and Ohnesorge, improves the ratio to at most $4.147$ on every platform, and for $q$ types to $1+\omega$, where $\omega-\ln\omega=q$ and $\omega\ge1$. For large $R$, no rounding of this linear program improves on $4.146$ if the loads plus the critical path are compared with its optimal value. When CPU tasks are moldable and GPU tasks sequential, a configuration linear program, a bi-criteria rounding and list scheduling with an allotment cap give a ratio of at most $6.866$ with a single schedule, and averaging lowers it to $5.287$ (from previous work we can derive $7.83$, if there are at least $7$ processors of each type). For many cores, no analysis of a single run that gives every task a certificate proves a ratio smaller than $\varphi^4\approx6.854$ by a constant for all numbers of GPUs. Experiments on random graphs and tile Cholesky and LU factorizations show that averaging also gives better schedules on random graphs, that per-task rounding can overload one type of processor, and that splitting groups of identical tasks as in the linear program makes rounding competitive with HeteroPrio.

\end{abstract}

\section{Introduction}\label{sec:introduction}
Most computing nodes now combine multicore CPUs with accelerators such as GPUs. Task-based runtime systems such as StarPU~\cite{Augonnet11} and PaRSEC~\cite{Bosilca13} describe an application as a directed acyclic graph (DAG) of tasks and decide at run time which resource executes each task. A task may run much faster on a GPU than on a CPU core, or much slower, so its processing time depends on the type of the resource in an arbitrary way. This leads to the following problem: given a DAG of tasks and a platform with $m$ identical CPUs and $k$ identical GPUs, choose a resource type for every task and schedule the tasks so that the last one finishes as early as possible. In the notation of the survey~\cite{Beaumont20}, this is the problem $(Pm,Pk)\mid prec\mid\Cmax$.

On identical processors, Graham's list scheduling is a $2$-approximation~\cite{Graham66}, and this is best possible under a variant of the Unique Games Conjecture~\cite{Bansal09,Svensson11}. On hybrid platforms, list scheduling and popular heuristics such as HEFT~\cite{Topcuoglu02} can be arbitrarily bad~\cite{Amaris19}. Algorithms with guarantees therefore work in two phases: they first decide the type of every task, usually by rounding a linear program (LP), and then schedule the tasks by list scheduling. Kedad-Sidhoum, Monna and Trystram~\cite{Kedad15} rounded the LP at the threshold $1/2$ and obtained a $6$-approximation. Amaris et al.~\cite{Amaris19} extended this approach to $q$ types with ratio $q(q+1)$. Fagnon, Kacem, Lucarelli and Simon~\cite{Fagnon20} improved the ratio for two types to $3+4\sqrt{(1-K/M)/(2-K/M)}\le3+2\sqrt2\approx5.83$, where $M\ge K$ are the numbers of processors of the two types, and showed a lower bound of $3$ for every ratio $M/K$ under a complexity hypothesis of Bazzi and Norouzi-Fard~\cite{Bazzi15}. The list scheduling algorithm HeteroPrio with spoliation has an approximation ratio between $1+M/K$ and $2+M/K$~\cite{EyraudDubois20}. Most recently, Fagnon, Lucarelli and Rapine~\cite{Fagnon24} obtained the ratio $q+1+2\sqrt{q-1}$ for $q$ types, that is, $5$ for two types, and for two types also the bounds $1+2\sqrt{R}$ and, for $R>\varphi$, $3-1/R+2\sqrt{1-1/R}$, where $R=M/K$ and $\varphi=(1+\sqrt5)/2$. Closing the gap between $3$ and $5$ is an open problem~\cite{Fagnon24}. These algorithms are offline: they know the whole graph. Runtime systems decide online, when tasks become ready; in this setting, Amaris et al.~\cite{Amaris19} gave a $4\sqrt R$-competitive algorithm, and Canon et al.~\cite{Canon20} proved that no online algorithm is better than $\sqrt R$-competitive and gave a $(2\sqrt R+1)$-competitive algorithm. Constant ratios thus require knowledge of the graph, which a runtime system has when the whole graph is submitted before it is executed.

Many tasks of scientific codes are themselves parallel and can use several CPU cores. A \emph{moldable} task chooses its number of processors when it starts and keeps it until it completes. For moldable tasks with precedence constraints on identical processors, Lep\`{e}re, Trystram and Woeginger~\cite{Lepere02b} gave a $(3+\sqrt5)$-approximation, which was improved in~\cite{Jansen06,Chen18} and, under additional assumptions on the speedup, in~\cite{Jansen11,Chen13}; recent work reached $3.0035$ when the work of a task is a convex function of its processing time and $2.9346$ for concave speedup functions~\cite{Chen26}, and Jansen and Ohnesorge obtained $2.8027$ for the same convex model~\cite{Jansen26}. On hybrid platforms with moldable CPU tasks, the case of \emph{independent} tasks has been studied: Bleuse et al.~\cite{Bleuse17} gave a $(3/2+\varepsilon)$-approximation that solves an integer linear program and a polynomial-time $(2+\varepsilon)$-approximation; Germann et al.~\cite{Germann24} gave a fast $3/2$-dual approximation, and Edler, Jansen and Ohnesorge~\cite{Edler26} recently combined this framework with their algorithm for monotone moldable jobs and obtained the ratio $2\sqrt e/(2\sqrt e-1)+\varepsilon\approx1.4353+\varepsilon$. Multi-resource moldable workflows~\cite{Perotin21,Perotin24jpdc}, in which a task may use several resource types at the same time, are a more general model. The model of~\cite{Perotin21} allows an allocation to contain no resource of some type. Our problem can then be written in it: with $l$ cores and no GPU a task takes its CPU time, with at least one GPU and no core its GPU time, and with both the smaller of the two. If the bound on the speedup assumed in~\cite{Perotin21} is read as void when a type is added that was not used before, the theorem of~\cite{Perotin21} for two resource types gives the ratio $2\varphi+2\sqrt{2\varphi}+1\approx7.83$ when there are at least $7$ cores and $7$ GPUs. We know of no algorithm designed for moldable CPU tasks and sequential GPU tasks linked by precedence constraints, and of no constant ratio for fewer than $7$ GPUs, the common case.

\subsection{Our Contributions}
\begin{itemize}
\item \textbf{Sequential tasks on two types (Section~\ref{sec:seq}).} We give a rounding rule, $\DOM$, that controls for every task both its contribution to the loads and its processing time, with weight $1$ on the type that has more processors and a larger weight on the other type. List scheduling after $\DOM$ is a $\rho(R)$-approximation, where
$$\rho(R)=2+\min\Big\{R,\ \min_{1<v\le R}\Big(v+\frac{(1-\sqrt{v/R})^2}{v-1}\Big)\Big\}.$$
We have $\rho(1)=3$, $\rho(4)\approx3.80$, $\rho(16)\approx4.35$, $\rho(R)<5$ for every $R$, and $\rho(R)\to5$ as $R\to\infty$. For every $R>1$, $\rho(R)$ is strictly smaller than the best bound of~\cite{Fagnon24} (Theorem~\ref{thm:dom} and Proposition~\ref{prop:compare}). On a platform with $M\ge K$ processors, the guarantee is in fact $\rho(M,K)$, with $\rho(R)-1/K\le\rho(M,K)\le\rho(R)$, for instance $\rho(M,M)=3-1/M$ and $\rho(16,4)\approx3.71$.
\item \textbf{A list scheduling lemma with allotment caps (Section~\ref{sec:pre}).} For any number of processor types, some of them moldable, we bound the makespan of greedy list scheduling when the allotments of each type are capped (Lemma~\ref{lem:list}). The lemma combines the cap of Lep\`{e}re, Trystram and Woeginger~\cite{Lepere02b} with the observation of Jansen and Ohnesorge~\cite{Jansen26} that only the work outside the critical chain has to be charged to the times at which a task of the chain waits; they proved it for one type, and we extend it to several types. Every task of the chain then counts with a coefficient below $1$ that depends on its type and allotment, which improves both guarantees on platforms with few processors.
\item \textbf{Moldable CPU tasks (Section~\ref{sec:mold}).} For moldable CPU tasks and sequential GPU tasks with precedence constraints, a configuration LP, a bi-criteria rounding and list scheduling with an allotment cap give an approximation ratio of at most $6.866$ for every $m$; the ratio tends to $\varphi^4\approx6.854$ as $m\to\infty$ (Theorem~\ref{thm:mold} and Corollary~\ref{cor:mold}). For a given platform the guarantee is smaller, for instance $6.284$ for $8$ cores and one GPU and $6.759$ for $64$ cores and up to $40$ GPUs. The algorithm extends to $q$ types (Theorem~\ref{thm:qtypes}).
\item \textbf{A barrier for certificate-based analysis (Section~\ref{sec:barrier}).} Both analyses consider a single schedule and combine Lemma~\ref{lem:list} with a certificate for every task: the chosen option is cheap and fast compared with the fractional assignment of that task. We show that for moldable CPU tasks this combination cannot beat Theorem~\ref{thm:mold} unless it exploits the platform: for many cores, no such analysis proves a ratio below $\varphi^4-\varepsilon$ for all numbers of GPUs, even when the work of every task is a convex function of its processing time (Theorem~\ref{thm:barrier}). Analyses that average over several runs, round several tasks jointly, use another scheduling bound or a stronger relaxation are not covered.
\item \textbf{Averaging over time thresholds (Section~\ref{sec:avg}).} Jansen and Ohnesorge~\cite{Jansen26} average their analysis on identical processors over several thresholds and caps. We round with several time thresholds, with a distribution given in closed form, and keep the best schedule. One theorem covers any number of types, moldable or sequential (Theorem~\ref{thm:avg}). For two sequential types the ratio is below $4.147$ on every platform, for instance $3.75$ instead of $4.32$ on $64$ CPUs and $4$ GPUs; for $q$ sequential types it is $1+\omega(q)$ with $\omega(q)-\ln\omega(q)=q$ and $\omega(q)\ge1$, below the bound $q+1+2\sqrt{q-1}$ of~\cite{Fagnon24} for every $q\ge2$; for moldable CPU tasks it is at most $5.287$, below the barrier $\varphi^4$, and $4.75$ on $64$ cores and $4$ GPUs. For two sequential types and $R\to\infty$, the constant $4.146$ is best possible for every rounding, per task or not, if the loads plus the critical path are compared with the LP optimum (Proposition~\ref{prop:twophase}).
\item \textbf{Experiments (Section~\ref{sec:exp}).} On random task graphs and on tile Cholesky and LU task graphs with measured kernel acceleration factors, $\DOM$ has the smallest average ratio to the LP lower bound among the LP-based rules that round every task separately and compute one schedule. Averaging over five thresholds lowers the average on random graphs from $1.062$ to $1.029$. On large tile graphs with many CPUs, the dynamic scheduler HeteroPrio is better: the LP splits many tasks with identical processing times between the two types, and a rule that rounds every task separately moves too many of them to one type. Splitting such groups in the proportions of the LP, while also trying $\DOM$ itself to keep its guarantee, makes LP rounding competitive with HeteroPrio: on the tile graphs, the average ratio is $1.248$, against $1.274$ for HeteroPrio and $1.268$ for the best of three variants of HeteroPrio, and on the larger graphs the two approaches are statistically indistinguishable. With our default speedup models, the moldable algorithm has average ratios of at most $1.37$ on random graphs and $1.38$ on tile graphs; a moldable variant of HEFT is better when the CPU kernels scale almost linearly.
\end{itemize}

\subsection{Organization}
Section~\ref{sec:pre} defines the model, the LP relaxation and the list scheduling lemma. Section~\ref{sec:seq} treats sequential tasks on two types, Section~\ref{sec:mold} moldable CPU tasks, Section~\ref{sec:barrier} the limits of certificate-based analysis, and Section~\ref{sec:avg} averaging over time thresholds. Section~\ref{sec:exp} reports experiments, and Section~\ref{sec:conclusion} concludes.

\section{Model and Preliminaries}\label{sec:pre}
\subsection{Platform and Tasks}
The platform has $q$ types of processors; type $t\in\{1,\dots,q\}$ consists of $m_t$ identical processors. A set $J$ of $n$ tasks is subject to precedence constraints given by a DAG $G=(J,E)$: if $(i,j)\in E$, task $j$ starts only after task $i$ completes. A chain is a path of $G$. On type $t$, task $j$ may use $l\in\{1,\dots,m_t\}$ processors and then takes time $p_{j,t}(l)\in[0,\infty]$; its work is $W_{j,t}(l)=l\,p_{j,t}(l)$. A type is \emph{sequential} if a task can use only one of its processors, so that $l=1$ is the only allotment, and \emph{moldable} otherwise. On a moldable type we assume, for every task:
\begin{itemize}
\item[\Aone] the processing time $p_{j,t}(l)$ is non-increasing in $l$;
\item[\Atwo] the work $W_{j,t}(l)$ is non-decreasing in $l$.
\end{itemize}
A schedule gives each task $j$ a type $t_j$, an allotment $l_j$ and a start time $S_j\ge0$; the task completes at time $C_j=S_j+p_{j,t_j}(l_j)$ and occupies $l_j$ processors of type $t_j$ during $[S_j,C_j)$ without preemption. At every time, at most $m_t$ processors of type $t$ are occupied, and $S_j\ge C_i$ for every $(i,j)\in E$. Since the processors of a type are identical, such a schedule can always be realized on concrete processors. The makespan $\Cmax=\max_jC_j$ is the largest completion time, and $\OPT$ denotes the optimal makespan. As usual for moldable tasks, the input lists $p_{j,t}(l)$ for every task, type and allotment, so that it contains $\Theta(n\sum_tm_t)$ numbers besides the graph; our algorithms run in time polynomial in $n$, the number of edges and $\sum_tm_t$, also when the times are given by a formula such as Amdahl's law.

\paragraph{Limitations of the model.} As in~\cite{Kedad15,Fagnon20,Fagnon24,EyraudDubois20}, the model ignores the transfers of data between the memories of the CPUs and of the GPUs, as well as the limited memory of the GPUs. When a task runs on a GPU and one of its predecessors on a CPU, or conversely, its input data must first be transferred. Runtime systems prefetch data and overlap transfers with computation, but our guarantees do not cover the transfers, and the experiments of Section~\ref{sec:exp} do not model them either. If a delay $c_{ij}$ is added on every edge $(i,j)$ whose endpoints run on different types, the proof of Lemma~\ref{lem:list} below still works when a task counts as ready once the data of all its predecessors have arrived, $\LIST$ also scans the tasks at these times, and the chain follows, from each task, the predecessor whose data arrives last: the time between the completion of this predecessor and the arrival of its data is charged to the chain. Inequality~\eqref{eq:list} then holds with the delays along the chain added to its right-hand side. The LP does not bound these delays; extending the LP and the roundings accordingly is left for future work.

For task $j$ let $O_j$ be the set of its \emph{options} $o=(t,l)$ with finite time; we assume $O_j\ne\emptyset$, since otherwise no schedule exists. We write $t(o)$, $p_{j,o}$ and $W_{j,o}$ for the type, time and work of option $o$: for $o=(t,l)$, $t(o)=t$, $p_{j,o}=p_{j,t}(l)$ and $W_{j,o}=W_{j,t}(l)=l\,p_{j,t}(l)$, the processor-time that $j$ uses when it runs on $l$ processors of type $t$. We also write
$$\ell_{j,o}=\frac{W_{j,o}}{m_{t(o)}}$$
for its \emph{normalized load}, the time that its work would take if it were spread over all processors of its type.

\subsection{The Linear Programming Relaxation}\label{sec:lp}
For every task $j$ and option $o\in O_j$, the variable $y_{j,o}\ge0$ is the fraction of $j$ executed with option $o$. The configuration LP is
\begin{align}
\CLP\qquad \min\ \ & \lambda\notag\\
\text{s.t.}\ \ & \textstyle\sum_{o\in O_j}y_{j,o}=1, && j\in J,\label{lp:assign}\\
& \tau_j=\textstyle\sum_{o\in O_j}y_{j,o}\,p_{j,o}, && j\in J,\label{lp:tau}\\
& \textstyle\sum_{j\in J}\sum_{o\in O_j:\,t(o)=t}y_{j,o}\,\ell_{j,o}\le\lambda, && t=1,\dots,q,\label{lp:load}\\
& C_j\ge C_i+\tau_j, && (i,j)\in E,\label{lp:prec}\\
& \tau_j\le C_j\le\lambda, && j\in J,\label{lp:len}\\
& y_{j,o}\ge0, && j\in J,\ o\in O_j.\notag
\end{align}
Here $\tau_j$ is the processing time of task $j$ in the fractional solution, which we call its \emph{LP time}; the variable $C_j$ stands for its completion time and $\lambda$ for the makespan. For a task $j$ we call $y_j=(y_{j,o})_{o\in O_j}$ its \emph{fractional assignment}, and we write
$$X_{j,t}=\sum_{o\in O_j:\,t(o)=t}y_{j,o}\,\ell_{j,o}$$
for its LP load on type $t$.

\begin{lem}\label{lem:lp}
Let $\lambda^*$ be the optimal value of \CLP. Then $\lambda^*\le\OPT$. The LP has $O(n\sum_t m_t)$ variables and can be solved in polynomial time.
\end{lem}
\begin{proof}
Take an optimal schedule and set $y_{j,o}=1$ for the option that it uses for task $j$, $C_j$ to the completion time of $j$ and $\lambda=\OPT$. Then $\tau_j$ is the processing time of $j$, so \eqref{lp:prec} and \eqref{lp:len} hold. In this schedule, the processors of type $t$ provide the processor-time $m_t\OPT$ in $[0,\OPT]$, and the tasks assigned to type $t$ use $\sum_{j:t_j=t}W_{j,o_j}$ of it, where $o_j$ is the option of task $j$; dividing by $m_t$ gives \eqref{lp:load}. The size bound is immediate.
\end{proof}

With two sequential types, \CLP\ is the relaxation of Kedad-Sidhoum et al.~\cite{Kedad15}, used in~\cite{Fagnon20,Fagnon24}.

Every chain $P$ of $G$ satisfies $\sum_{j\in P}\tau_j\le\lambda^*$. Indeed, for a chain $P=(j_r,\dots,j_1)$, \eqref{lp:len} gives $C_{j_r}\ge\tau_{j_r}$, and~\eqref{lp:prec} gives $C_{j_{i}}\ge C_{j_{i+1}}+\tau_{j_{i}}$ for each step along the chain; adding these inequalities gives $C_{j_1}\ge\sum_{j\in P}\tau_j$, and $C_{j_1}\le\lambda^*$ by~\eqref{lp:len}.

\paragraph{Integrality gap.} With two types, the integrality gap of \CLP\ is at least $3-1/M$, where $M$ is the larger number of processors. Let A be the type with $M$ processors and B the other one, with $K$ processors, and let $N$ be an integer. Take three groups of tasks: $(M-1)N$ tasks of length $1/N$ that can run only on A, $KN$ tasks of length $1/N$ that can run only on B, and one task of length $1$ that can run only on A. Every task of the first group precedes every task of the second, and these all precede the long task. On a moldable type, let the times be the same for every allotment, which satisfies \Aone\ and \Atwo. No two groups can overlap in a schedule, so $\OPT\ge(M-1)/M+1+1=3-1/M$. In the LP, both loads are $1$ if every task uses one processor, and every chain has length at most $1+2/N$, so $\lambda^*\le1+2/N$; let $N\to\infty$. For $q$ types, the same construction with one group of short tasks for every type and the long task on a type with the most processors gives the gap $q+1-1/\max_tm_t$. For two types, a guarantee of the form $\Cmax\le\rho\,\lambda^*$, which is the form in which our theorems are proved, therefore requires $\rho\ge3-1/M$. This limits analyses that use $\lambda^*$ as their only lower bound on $\OPT$, not the algorithms themselves: when $M$ divides $N$, every list schedule of this instance with one processor per task is optimal. Likewise, the ratios $\Cmax/\lambda^*$ reported in Section~\ref{sec:exp} are upper bounds on $\Cmax/\OPT$, and part of a ratio above $1$ may come from the gap between $\lambda^*$ and $\OPT$ rather than from the algorithm.

\subsection{List Scheduling with Allotment Caps}
An \emph{allocation} gives every task a type $t_j$ and an allotment $l_j\le m_{t_j}$; we write $p_j=p_{j,t_j}(l_j)$ for its processing time. \emph{Greedy list scheduling} ($\LIST$) fixes a priority order of the tasks. At time $0$ and whenever a task completes, it scans the ready tasks (those whose predecessors have all completed) that have not started, in priority order, and starts each task $j$ for which at least $l_j$ processors of type $t_j$ are idle. Let $W_t$ be the total work $\sum_{j:t_j=t}l_jp_j$ on type $t$.

The next lemma combines two arguments. Lep\`{e}re, Trystram and Woeginger~\cite{Lepere02b} capped the allotments on a single moldable type, so that a waiting task always finds few idle processors. Jansen and Ohnesorge~\cite[Lemma~5]{Jansen26} observed that, at a time when a task of the chain waits, the busy processors run tasks outside the chain, so that only the work outside the chain has to be charged to these times; for a single type with cap $\mu$ they obtained $\Cmax\le\sum_{j\in P}p_j+\sum_{j\notin P}l_jp_j/(m-\mu+1)$. We extend their bound to several types, each with its own cap, and write it with the total works $W_t$.

\begin{lem}\label{lem:list}
For every type $t$ let $\mu_t$ be an integer with $1\le\mu_t\le m_t$, let $Q_t=m_t-\mu_t+1$, and assume that $l_j\le\mu_{t_j}$ for every task $j$. Then the schedule computed by $\LIST$ contains a chain $P$ such that
\begin{equation}\label{eq:list}
\Cmax\le\sum_{t=1}^q\frac{W_t}{Q_t}+\sum_{j\in P}\Big(1-\frac{l_j}{Q_{t_j}}\Big)p_j .
\end{equation}
\end{lem}
\begin{proof}
\emph{The chain.} Let $j_1$ be a task that completes at time $\Cmax$. While $j_i$ has a predecessor, let $j_{i+1}$ be a predecessor of $j_i$ with the latest completion time. This gives a chain $P=(j_r,\dots,j_1)$, where $j_r$ has no predecessor. Since $j_{i+1}$ completes no later than $j_i$ starts, the execution intervals of the tasks of $P$ are disjoint and ordered in time, and the last one ends at $\Cmax$. Let $\Gamma=[0,\Cmax)\setminus\bigcup_{j\in P}[S_j,C_j)$ be the set of \emph{gap} times, the times at which no task of $P$ runs. Then $[0,\Cmax)$ is the disjoint union of $\Gamma$ and the execution intervals of the tasks of $P$, so
$$\Cmax=|\Gamma|+\sum_{j\in P}p_j ,$$
where $|\cdot|$ denotes total length. Every $\theta\in\Gamma$ lies in $[C_{j_{i+1}},S_{j_i})$ for some $i$, or in $[0,S_{j_r})$; we say that $j_i$, respectively $j_r$, \emph{waits} at $\theta$. The waiting task is ready at $\theta$: the predecessor $j_{i+1}$ completes last among the predecessors of $j_i$, so all of them have completed, and $j_r$ has no predecessor. It has not started yet.

\emph{Busy processors at gap times.} Between two consecutive events (start times and completion times), neither the set of ready tasks nor the number of idle processors changes. At each event, $\LIST$ scans all ready tasks and starts every one for which enough processors are idle at that moment, so after the event no ready task that has not started fits. Hence, if $j$ waits at $\theta$, consider the last event at or before $\theta$: after it, $j$ was ready and did not fit, so fewer than $l_j$ processors of type $t_j$ are idle at $\theta$, so at least $m_{t_j}-l_j+1\ge Q_{t_j}$ of them are busy. None of them runs a task of $P$: the tasks of $P$ before $j$ have completed, those after $j$ have not started, and $j$ itself waits.

\emph{Counting.} Let $\Gamma_t$ be the set of gap times at which the waiting task has type $t$; the sets $\Gamma_t$ partition $\Gamma$. During $\Gamma_t$, at least $Q_t$ processors of type $t$ run tasks outside $P$, so the processors of type $t$ spend at least $Q_t|\Gamma_t|$ processor-time on tasks outside $P$. The total processor-time of the tasks of type $t$ outside $P$ is $W_t-\sum_{j\in P:\,t_j=t}l_jp_j$, hence
$$|\Gamma_t|\le\frac1{Q_t}\Big(W_t-\sum_{j\in P:\,t_j=t}l_jp_j\Big).$$
Summing over $t$ and using $\Cmax=\sum_t|\Gamma_t|+\sum_{j\in P}p_j$,
$$\Cmax\le\sum_t\frac{W_t}{Q_t}-\sum_{j\in P}\frac{l_jp_j}{Q_{t_j}}+\sum_{j\in P}p_j ,$$
which is~\eqref{eq:list}.
\end{proof}

The coefficient of a task of $P$ in~\eqref{eq:list} is $1-l_j/Q_{t_j}$: the work $l_jp_j$ of this task is already contained in $W_{t_j}$, where it accounts for the time $l_jp_j/Q_{t_j}$, so only the rest of its processing time $p_j$ has to be added. It is at most $1-1/Q_{t_j}$, and it equals
$$\gamma_t=1-\frac{\mu_t}{Q_t}=\frac{m_t-2\mu_t+1}{m_t-\mu_t+1}$$
for a task of type $t$ that uses exactly the cap. The analysis of Section~\ref{sec:mold} uses $\gamma_t$ for the tasks whose rounded option has $l\ge\mu_t$ processors: after the cap, such a task runs on exactly $\mu_t$ processors, so its coefficient is $\gamma_t$. For $\mu_t\le(m_t+1)/2$, the bound~\eqref{eq:list} therefore implies the bound of~\cite{Lepere02b}, extended to several types, in which the tasks of the chain that use exactly the cap have coefficient $\gamma_t$ and the others coefficient $1$.

When every type is sequential ($\mu_t=1$, $Q_t=m_t$ and $l_j=1$), \eqref{eq:list} becomes
\begin{equation}\label{eq:graham}
\Cmax\le\sum_t\frac{W_t}{m_t}+\sum_{j\in P}\Big(1-\frac1{m_{t_j}}\Big)p_j .
\end{equation}
For a single type, this is Graham's bound $\Cmax\le W/m+(1-1/m)\sum_{j\in P}p_j$~\cite{Graham66}. For several types, it is a bound for typed task systems with a coefficient for every type; it is often used with coefficient $1$ on the chain~\cite{Kedad15,Fagnon24}. It implies the theorem of Jaffe~\cite{Jaffe80} that, when the type of every task is fixed, every list schedule is at most $q+1-1/\max_tm_t$ times as long as an optimal one; Jaffe also proved that this factor is best possible.

\subsection{Per-Task Certificates}
The analyses of Sections~\ref{sec:seq} and~\ref{sec:mold} choose, for every task, an option that is cheap and fast compared with its fractional assignment.

\begin{defs}\label{def:cert}
Let $c_1,\dots,c_q>0$ be \emph{load weights}, $u_1,\dots,u_q\ge0$ \emph{load multipliers} and $v\ge1$ a \emph{time multiplier}. For a task $j$ with fractional assignment $y_j$, an option $o\in O_j$ is a \emph{certificate} if
$$c_{t(o)}\,\ell_{j,o}\le\sum_{t=1}^qu_tX_{j,t}\qquad\text{and}\qquad p_{j,o}\le v\,\tau_j .$$
\end{defs}

\begin{lem}\label{lem:cert}
Let $(y,\tau,C,\lambda^*)$ be an optimal solution of \CLP, and let every task $j$ be given an option $o_j$ that is a certificate. Then
$$\sum_{t=1}^qc_t\sum_{j:\,t(o_j)=t}\ell_{j,o_j}\le\Big(\sum_{t=1}^qu_t\Big)\lambda^*\qquad\text{and}\qquad\sum_{j\in P}p_{j,o_j}\le v\lambda^*\ \text{ for every chain }P .$$
\end{lem}
\begin{proof}
Summing the first inequality of Definition~\ref{def:cert} over all tasks gives
$$\sum_tc_t\sum_{j:\,t(o_j)=t}\ell_{j,o_j}\le\sum_j\sum_tu_tX_{j,t}=\sum_tu_t\sum_jX_{j,t}\le\Big(\sum_tu_t\Big)\lambda^* ,$$
because $\sum_jX_{j,t}\le\lambda^*$ for every $t$ by~\eqref{lp:load}. Summing the second inequality over the tasks of $P$ gives $\sum_{j\in P}p_{j,o_j}\le v\sum_{j\in P}\tau_j\le v\lambda^*$.
\end{proof}

The next lemma is a filtering argument in the spirit of Lin and Vitter~\cite{Lin92}.

\begin{lem}\label{lem:markov}
Let $y_j$ be a fractional assignment of task $j$, let $\kappa_o\ge0$ be a cost for every $o\in O_j$, and let $\bar\kappa_j=\sum_oy_{j,o}\kappa_o$. If $\alpha,\beta>1$ and $1/\alpha+1/\beta\le1$, then some option $o$ with $y_{j,o}>0$ satisfies $\kappa_o\le\alpha\bar\kappa_j$ and $p_{j,o}\le\beta\tau_j$.
\end{lem}
\begin{proof}
Let $O_\kappa=\{o:\kappa_o>\alpha\bar\kappa_j\}$ be the set of expensive options and $O_p=\{o:p_{j,o}>\beta\tau_j\}$ the set of slow options, and write $y_j(O')=\sum_{o\in O'}y_{j,o}$ for a set $O'$ of options. If $\bar\kappa_j=0$, every option with $y_{j,o}>0$ has cost $0$, so $y_j(O_\kappa)=0$. Otherwise, if $y_j(O_\kappa)>0$, then $y_j(O_\kappa)\,\alpha\bar\kappa_j<\sum_{o\in O_\kappa}y_{j,o}\kappa_o\le\bar\kappa_j$, because the costs are non-negative, so $y_j(O_\kappa)<1/\alpha$. In the same way, with the times and $\tau_j$ in place of the costs and $\bar\kappa_j$, either $y_j(O_p)=0$ or $y_j(O_p)<1/\beta$. Hence $y_j(O_\kappa\cup O_p)<1/\alpha+1/\beta\le1$. Since the $y_{j,o}$ sum to $1$, some option with $y_{j,o}>0$ lies outside $O_\kappa\cup O_p$; it is neither expensive nor slow.
\end{proof}

\section{Sequential Tasks on Two Types}\label{sec:seq}
In this section both types are sequential. We call A the type with more processors and B the other one, with $M$ and $K$ processors, $M\ge K$, and set
$$R=\frac MK\ge1 .$$
On typical nodes, A is the CPU type and B the GPU type, but the analysis depends only on which type has more processors; if $M=K$, either type can be A. Task $j$ takes time $a_j$ on a processor of type A and $b_j$ on a processor of type B. We write $x_j=y_{j,(\mathrm A,1)}$, so that $\tau_j=x_ja_j+(1-x_j)b_j$, $X_{j,\mathrm A}=x_ja_j/M$ and $X_{j,\mathrm B}=(1-x_j)b_j/K$. If a task cannot run on one of the two types, its time there is $\infty$ and its share is $0$; we read the products $0\cdot\infty$ in these formulas as $0$.

\paragraph{Rule $\DOM(u,v)$.} Let $u\ge1$ and $v\ge1$. Solve \CLP. For every task $j$ let
$$\Phi_j=\frac{x_ja_j}{M}+u\,\frac{(1-x_j)b_j}{K}.$$
Type A is \emph{admissible} for $j$ if $a_j/M\le\Phi_j$ and $a_j\le v\tau_j$; type B is admissible if $b_j/K\le\Phi_j$ and $b_j\le v\tau_j$. Assign every task to an admissible type, and schedule with $\LIST$.

In the terms of Definition~\ref{def:cert}, an admissible type is a certificate with load weights $c_\mathrm A=c_\mathrm B=1$, load multipliers $u_\mathrm A=1$, $u_\mathrm B=u$ and time multiplier $v$: the type with more processors gets load multiplier $1$. Theorem~\ref{thm:dom} shows that an admissible type always exists for suitable $(u,v)$. When both types are admissible, any choice keeps the guarantee; our implementation follows the LP ($x_j\ge1/2$). Choosing instead, among the types with $p\le v\tau_j$, the one with the smaller normalized load gives an admissible type whenever there is one; this is the algorithm of Fagnon et al.~\cite{Fagnon24} with their parameter set to $v$. Theorem~\ref{thm:dom} therefore also improves the analysis of that algorithm.

For $1<v\le R$ let
$$h_R(v)=1+\frac{(1-\sqrt{v/R})^2}{v-1},$$
and let
\begin{equation}\label{eq:rho}
\rho(R)=2+\min\Big\{R,\ \min_{1<v\le R}\big(v+h_R(v)-1\big)\Big\},
\end{equation}
with the convention that the inner minimum is $+\infty$ when $R=1$. The inner minimum exists: the function is continuous on $(1,R]$ and tends to $+\infty$ as $v\to1^+$ when $R>1$. The guarantee of $\DOM$ also uses the coefficients $1-1/M$ and $1-1/K$ of the chain in~\eqref{eq:graham}; it is
\begin{equation}\label{eq:rhoMK}
\rho(M,K)=\min\Big\{2+R-\frac1K,\ \min_{1<v\le R}\Big(1+h_R(v)+v\Big(1-\frac1M\Big)\Big)\Big\},
\end{equation}
with the same convention for $R=1$. Each term of~\eqref{eq:rhoMK} is the corresponding term of~\eqref{eq:rho} minus $v/M$: the first term is $(2+R)-R/M$ with $v=R$, and $1+h_R(v)+v(1-1/M)=\big(2+v+h_R(v)-1\big)-v/M$. Since $0<v/M\le R/M=1/K$, every term decreases by at most $1/K$, and so does the minimum:
\begin{equation}\label{eq:rhoMKsandwich}
\rho(R)-\frac1K\ \le\ \rho(M,K)\ \le\ \rho(R),
\end{equation}
so $\rho(M,K)$ tends to $\rho(R)$ when $M$ and $K$ grow with a fixed ratio $R$. For $M=K$ we have $R=1$, only the first term remains, and $\rho(M,K)=3-1/K=3-1/M$.

\begin{thm}\label{thm:dom}
Let $M\ge K\ge1$ and $R=M/K$. If the first term attains the minimum in~\eqref{eq:rhoMK}, let $(u,v)=(1,R)$; otherwise let $v$ attain the inner minimum in~\eqref{eq:rhoMK} and $u=h_R(v)$. Then every task has an admissible type, and $\DOM(u,v)$ followed by $\LIST$ is a $\rho(M,K)$-approximation algorithm for $(Pm,Pk)\mid prec\mid\Cmax$; in particular, it is a $\rho(R)$-approximation algorithm.
\end{thm}
\begin{proof}
Assume first that every task has an admissible type. By~\eqref{eq:graham}, for some chain $P$,
$$\Cmax\le\frac{W_\mathrm A}M+\frac{W_\mathrm B}K+\sum_{j\in P}\Big(1-\frac1{m_{t_j}}\Big)p_j .$$
The tasks of $P$ may run on either type: a task on type A has coefficient $1-1/M$, and a task on type B has coefficient $1-1/K\le1-1/M$, because $K\le M$. Replacing every coefficient by the larger one, $1-1/M$, keeps the inequality, so $\Cmax\le W_\mathrm A/M+W_\mathrm B/K+(1-1/M)\sum_{j\in P}p_j$. We need a common coefficient because the certificates bound $\sum_{j\in P}p_j$ without regard to types: by Lemma~\ref{lem:cert} with $c_\mathrm A=c_\mathrm B=1$, $u_\mathrm A=1$ and $u_\mathrm B=u$, and since $W_\mathrm A/M$ and $W_\mathrm B/K$ are the sums of the normalized loads $a_j/M$ and $b_j/K$ of the tasks on each type, we get $W_\mathrm A/M+W_\mathrm B/K\le(1+u)\lambda^*$ and $\sum_{j\in P}p_j\le v\lambda^*$. Hence
$$\Cmax\le\Big(1+u+v\Big(1-\frac1M\Big)\Big)\lambda^* .$$
The factor $1+u+v(1-1/M)$ equals $\rho(M,K)$ for both choices of $(u,v)$. If the first term attains the minimum in~\eqref{eq:rhoMK}, then $(u,v)=(1,R)$, and since $R/M=1/K$,
$$1+1+R\Big(1-\frac1M\Big)=2+R-\frac RM=2+R-\frac1K ,$$
which is the first term and hence $\rho(M,K)$. Otherwise $v$ attains the inner minimum and $u=h_R(v)$, so $1+u+v(1-1/M)=1+h_R(v)+v(1-1/M)$ is this minimum, which is then $\rho(M,K)$. In both cases $\Cmax\le\rho(M,K)\lambda^*$. Lemma~\ref{lem:lp} gives $\lambda^*\le\OPT$, and~\eqref{eq:rhoMKsandwich} gives $\rho(M,K)\le\rho(R)$.

It remains to show that some type is admissible for every task $j$. Note that $u\ge1$: this is clear for $u=1$, and $h_R(v)\ge1$. If $b_j=0$, type B is admissible, because both of its conditions read $0\le\Phi_j$ and $0\le v\tau_j$. If a task cannot run on one of the types, the LP puts it entirely on the other type: for instance $x_j=1$ if $b_j=\infty$, and then $\Phi_j=a_j/M$ and $\tau_j=a_j$, so type A meets both conditions; symmetrically, $x_j=0$ gives $\Phi_j=u\,b_j/K\ge b_j/K$ and $\tau_j=b_j$, because $u\ge1$. So let $a_j<\infty$ and $0<b_j<\infty$, and write $s=a_j/b_j$ and $x=x_j$. Both conditions of each type compare quantities of the same kind, so we may divide every load by $b_j/K$ and every time by $b_j$. The load $a_j/M$ of type A becomes $(a_j/b_j)(K/M)=s/R$, the load of type B becomes $1$, and
$$\Phi=\frac{xs}{R}+u(1-x),\qquad \tau=xs+1-x .$$
Type A is admissible if $s/R\le\Phi$ and $s\le v\tau$; type B is admissible if $1\le\Phi$ and $1\le v\tau$.

\emph{Case $s\le1$.} Then $\Phi-s/R=(1-x)(u-s/R)\ge0$, since $u\ge1\ge s/R$, and $\tau-s=xs+1-x-s=(1-x)(1-s)\ge0$, since $x\le1$ and $s\le1$; that is, $\tau$ is a weighted average of $s$ and $1$ and hence at least the smaller value $s$. So type A meets the load condition and, because $s\le\tau\le v\tau$, the time condition; it is admissible.

\emph{Case $s>1$.} We first try type B and then show that type A is admissible whenever type B is not.

\emph{Type B.} Since $s>1$, $\tau=xs+(1-x)\ge1$, so type B meets its time condition $1\le v\tau$, because $v\ge1$. If also $\Phi\ge1$, type B meets its load condition and is admissible.

\emph{When type B fails.} Assume now $\Phi<1$. Since $u\ge1$, we have $\Phi=xs/R+u(1-x)\ge xs/R+1-x$, so $\Phi<1$ gives $x(1-s/R)>0$; hence $x>0$ and $s<R$. In particular $u-s/R>0$, and rearranging $xs/R+u(1-x)<1$ as $u-1<x(u-s/R)$ shows that type B fails exactly when
\begin{equation}\label{eq:xlow}
x>\frac{u-1}{u-s/R}.
\end{equation}

\emph{Type A.} Its load condition holds as in the first case: $\Phi-s/R=(1-x)(u-s/R)\ge0$, because $s/R<1\le u$. Its time condition $s\le v\tau=v\big(1+x(s-1)\big)$ is equivalent, since $s>1$, to
$$x\ge\frac{s-v}{v(s-1)} .$$
By~\eqref{eq:xlow}, $x$ exceeds the left-hand side of the following inequality. Hence the time condition of type A holds whenever type B fails, provided that
\begin{equation}\label{eq:domcond}
\frac{u-1}{u-s/R}\ \ge\ \frac{s-v}{v(s-1)}\qquad\text{for all }s\in(1,R).
\end{equation}

\emph{Proof of~\eqref{eq:domcond}.} For $s\le v$ the right-hand side is not positive, while the left-hand side is not negative. In particular, \eqref{eq:domcond} holds for $(u,v)=(1,R)$, since then every $s<R$ has $s<v$. For $s\in(v,R)$, both denominators are positive, and multiplying by $v(s-1)(u-s/R)>0$ turns~\eqref{eq:domcond} into
$$(u-1)\,v(s-1)\ \ge\ (s-v)\Big(u-\frac sR\Big).$$
Expanding both sides, $uvs-uv-vs+v\ge us-s^2/R-uv+vs/R$, which is
$$g(s)=\frac{s^2}{R}-Ds+v\ \ge\ 0,\qquad D=u+v+\frac vR-uv=v+\frac vR-u(v-1) .$$
For $u=h_R(v)$ we have $u(v-1)=v-1+(1-\sqrt{v/R})^2=v-2\sqrt{v/R}+v/R$, hence
$$D=2\sqrt{\frac vR}\qquad\text{and}\qquad g(s)=\frac{s^2}R-2s\sqrt{\frac vR}+v=\Big(\frac{s}{\sqrt R}-\sqrt v\Big)^2\ge0 .$$
This proves~\eqref{eq:domcond}, and type A is admissible.
\end{proof}

The proof also shows that the multiplier $h_R(v)$ cannot be lowered.

\begin{rem}\label{rem:tight}
Let $1<v<R$ and $1\le u<h_R(v)$. Since $D$ decreases in $u$ ($\partial D/\partial u=1-v<0$) and equals $2\sqrt{v/R}$ at $u=h_R(v)$, we get $D>2\sqrt{v/R}$. At $s=\sqrt{vR}$, which lies in $(v,R)$ because $v<R$, we have $s^2/R=v$, so $g(s)=2v-D\sqrt{vR}<2v-2\sqrt{v/R}\sqrt{vR}=0$. Hence, at this $s$, the left-hand side of~\eqref{eq:domcond} is smaller than the right-hand side. Both lie in $[0,1)$: the left-hand side because $u\ge1$ and $s/R<1$, the right-hand side because $s-v<v(s-1)$. A task with $a_j/b_j=s$ and $x_j$ strictly between them has no admissible type: type B fails the load condition by~\eqref{eq:xlow}, and type A fails the time condition. Hence, for every $v\in(1,R)$, no multiplier $u\in[1,h_R(v))$ guarantees an admissible type for every fractional assignment. Such assignments do occur in optimal solutions of \CLP: if $\lambda^*$ is determined by another, long task that can run only on type A, whose load there is below $\lambda^*$ because $M\ge2$ for $R>1$, then every fractional assignment of a sufficiently short task belongs to an optimal solution. In a numerical search we also found no improvement from a multiplier different from $1$ on type A.
\end{rem}

\begin{rem}\label{rem:alg}
Remark~\ref{rem:tight} concerns the rounding. For the whole algorithm, the bound $\rho(M,K)=1+u+v(1-1/M)$ consists of a load part $1+u$, from the terms $W_\mathrm A/M$ and $W_\mathrm B/K$ of~\eqref{eq:graham}, and a chain part $v(1-1/M)$; for the multipliers of $\rho(R)$ at $R=16$ these are $2.610$ and at most $1.737$. If the priority order is arbitrary, the ratio is at least $3-1/M$ on every platform, so Theorem~\ref{thm:dom} is tight for $M=K$. This follows from the lower bound of Jaffe~\cite{Jaffe80} for typed tasks, because $\DOM$ keeps the type of a task that can run on one type only. An explicit instance has $M(M-1)$ tasks of length $1/M$ on A, a very short task $t_1$ on A, $KN$ tasks of length $1/N$ on B and a very short task $t_2$ on B, all successors of $t_1$, and a task of length $1$ on A, the successor of $t_2$. If $t_1$ and $t_2$ have the lowest priorities, the three long phases follow each other, and the makespan is about $(1-1/M)+1+1$, whereas running $t_1$, $t_2$ and the long task immediately one after the other, and the tasks of length $1/M$ on the other $M-1$ processors of A, gives a makespan of about $1$. With the bottom levels as priorities, as in our implementation, the list schedule of this instance has a makespan of at most about $1+1/M$. For independent tasks, this priority orders the tasks by non-increasing processing time, so Graham's tight instance for this order~\cite{Graham69}, with $2M+1$ tasks on type A, shows a ratio of at least $4/3-1/(3M)$ with respect to both $\OPT$ and $\lambda^*$. The largest ratio $\Cmax/\lambda^*$ of $\DOM$ in the experiments of Section~\ref{sec:exp} is $1.93$, and this ratio also contains the gap between $\lambda^*$ and $\OPT$ (Section~\ref{sec:lp}). Whether $\rho(M,K)$ is tight for the algorithm when $M>K$ is open.
\end{rem}

\begin{prop}\label{prop:rho}
The function $\rho$ satisfies:
\begin{itemize}
\item[(i)] $\rho(1)=3$ and $\rho(R)\le2+R$;
\item[(ii)] $\rho$ is non-decreasing;
\item[(iii)] $\rho(R)\le4+(1-\sqrt{2/R})^2<5$ for $R\ge2$, hence $\rho(R)<5$ for every $R\ge1$;
\item[(iv)] $\rho(R)\ge5-2\sqrt{3/R}$ for $R\ge3$, hence $\lim_{R\to\infty}\rho(R)=5$.
\end{itemize}
\end{prop}
\begin{proof}
Write $f_R(v)=v+h_R(v)-1=v+(1-\sqrt{v/R})^2/(v-1)$.

(i) is immediate from~\eqref{eq:rho}.

(ii) Let $R'>R$. For $v\le R$, $\sqrt{v/R'}<\sqrt{v/R}\le1$, so $f_{R'}(v)>f_R(v)$. For $v\in(R,R']$, $f_{R'}(v)\ge v>R$. Since also $R'>R$, every term in the minimum defining $\rho(R')$, the first term $R'$ included, is larger than a term of the minimum defining $\rho(R)$ and hence at least $\rho(R)-2$.

(iii) For $R\ge2$, take $v=2$: $f_R(2)=2+(1-\sqrt{2/R})^2$. For $R<2$, (i) gives $\rho(R)<4$.

(iv) Let $R\ge3$ and $1<v\le R$. If $v\ge3$, then $f_R(v)\ge3$. If $v<3$, then $\sqrt{v/R}<\sqrt{3/R}$, and with $c=(1-\sqrt{3/R})^2$,
$$f_R(v)\ge 1+(v-1)+\frac{c}{v-1}\ge1+2\sqrt c=3-2\sqrt{3/R},$$
where the second step is the inequality between the arithmetic and geometric means, $(v-1)+c/(v-1)\ge2\sqrt c$. So every value of the inner minimum is at least $3-2\sqrt{3/R}$, and the first term $R\ge3$ is too; hence $\rho(R)\ge5-2\sqrt{3/R}$. Together with (iii), $\rho(R)\to5$.
\end{proof}

\paragraph{Comparison with previous bounds.} Fagnon et al.~\cite{Fagnon24} proved the bounds $1+2\sqrt R$ for every $R$ and $3-1/R+2\sqrt{1-1/R}$ for $R>\varphi$, where, as in the introduction, $\varphi=(1+\sqrt5)/2\approx1.618$ is the golden ratio, the positive root of $\varphi^2=\varphi+1$; their algorithm keeps for each task the types whose time is at most $\lambda$ times its LP time and chooses among them the one with the smaller normalized load, with $\lambda=\sqrt R$ and $\lambda=1+\sqrt{1-1/R}$ respectively. Taking the same values for our time multiplier $v$ shows that $\rho$ is strictly better.

\begin{prop}\label{prop:compare}
Let $B(R)=1+2\sqrt R$ for $1<R\le\varphi$ and $B(R)=\min\{1+2\sqrt R,\ 3-1/R+2\sqrt{1-1/R}\}$ for $R>\varphi$, the best bound of~\cite{Fagnon24}. Then $\rho(R)<B(R)$ for every $R>1$.
\end{prop}
\begin{proof}
Recall $\rho(R)\le2+f_R(v)$ for every $v\in(1,R]$. We show that $\rho(R)$ is below each of the two bounds wherever it applies.

\emph{The bound $1+2\sqrt R$.} Take $v=\sqrt R$ and let $r=R^{1/4}>1$. Then $v=r^2$, $\sqrt{v/R}=1/r$, $v-1=(r-1)(r+1)$ and $(1-1/r)^2=(r-1)^2/r^2$, so
$$2+f_R(v)=2+r^2+\frac{(r-1)^2}{r^2(r-1)(r+1)}=2+r^2+\frac{r-1}{r^2(r+1)} .$$
Since $1+2\sqrt R=1+2r^2$, we get $1+2\sqrt R-(2+f_R(v))=r^2-1-\frac{r-1}{r^2(r+1)}=(r-1)\big[(r+1)-1/(r^2(r+1))\big]$, which is positive because $r+1>2$ and $1/(r^2(r+1))<1/2$.

\emph{The bound $3-1/R+2\sqrt{1-1/R}$.} Let $R>\varphi$, $w=1/R$ and $v=1+\sqrt{1-w}$, so that $1<v<2$. Since $R>\varphi$, we have $R-1>1/R$, hence $(R-1)^2>(R-1)/R=1-w$ and $R-1>\sqrt{1-w}=v-1$; thus $v<R$. The bound to beat is $B_2=3-w+2\sqrt{1-w}=1-w+2v$. Since $v/R=vw$, we have $2+f_R(v)=2+v+(1-\sqrt{vw})^2/(v-1)$, so $2+f_R(v)<B_2$ is equivalent to $(1-\sqrt{vw})^2/(v-1)<v-1-w$. Multiplying by $v-1>0$ and using $(v-1)^2=1-w$, this is
$$\big(1-\sqrt{vw}\big)^2<(v-1)^2-w(v-1)=1-w-wv+w=1-vw .$$
Expanding the left-hand side, $1-2\sqrt{vw}+vw<1-vw$, that is, $vw<\sqrt{vw}$, which holds exactly when $vw<1$. This is true because $v<R=1/w$.
\end{proof}

\begin{rem}\label{rem:compare}
Two further comparisons follow. (i) The earlier bound $3+4\sqrt{(1-1/R)/(2-1/R)}$ of~\cite{Fagnon20} exceeds $B(R)$ for every $R>1$, so $\rho(R)$ is below it as well. Note that $(1-1/R)/(2-1/R)=(R-1)/(2R-1)$, which increases with $R$. For $R>\varphi$, the bound of~\cite{Fagnon20} is larger than its value $5.10\ldots$ at $R=\varphi$, while $3-1/R+2\sqrt{1-1/R}<5$. For $1<R\le\varphi$, we have $\sqrt R\le1+(R-1)/2$ and $(R-1)/2<2\sqrt{(R-1)/(2R-1)}$, the latter because, after squaring and dividing by $R-1>0$, it reads $(R-1)(2R-1)<16$, which holds because the left-hand side is below $2$; hence $1+2\sqrt R<3+4\sqrt{(R-1)/(2R-1)}$. (ii) Since $1+2\sqrt R\le2+R$, we also get $\rho(R)<2+R$ for every $R>1$. The value $2+R$ is the guarantee of the choice $(u,v)=(1,R)$, the first term in~\eqref{eq:rho}, for which the time condition $a_j\le R\tau_j$ hardly restricts the rounding. Thus, for every $R>1$, the inner minimum in~\eqref{eq:rho} is strictly smaller than the first term: controlling the processing time of every task, with $v<R$ and a larger load multiplier $u$ for type B, is strictly better than rounding by the loads alone, and $(u,v)=(1,R)$ is optimal only for $R=1$.
\end{rem}

\begin{figure}[tb]
\centering
\includegraphics{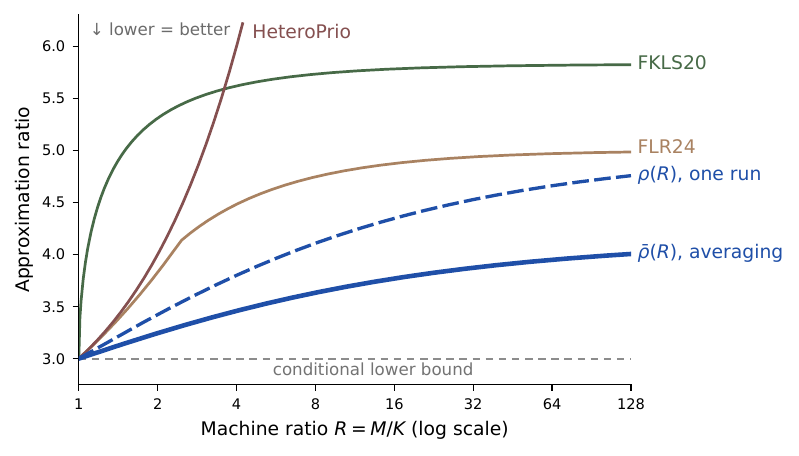}
\caption{Approximation ratios for two types of sequential processors as a function of $R=M/K$ (logarithmic scale): our bound $\rho(R)$ for one run and our bound $\bar\rho(R)$ for averaging over time thresholds (Section~\ref{sec:avg}), the better of the two bounds of FLR24~\cite{Fagnon24}, the bound of FKLS20~\cite{Fagnon20} and the upper bound $2+R$ of HeteroPrio~\cite{EyraudDubois20}. The dashed horizontal line is the lower bound $3$ of~\cite{Fagnon20}, which holds under a complexity hypothesis. The kink of the FLR24 curve at $R\approx2.45$ is where its second bound becomes the better one.}
\label{fig:rho}
\end{figure}

Table~\ref{tab:rho} and Figure~\ref{fig:rho} compare the bounds; the figure also shows the smaller bound that averaging over several runs gives in Section~\ref{sec:avg}. The best previous bound is $1+2\sqrt R$ for $R\le2.45$ and $3-1/R+2\sqrt{1-1/R}$ above. Typical nodes with $32$ or $64$ cores and $4$ or $8$ GPUs have $R\in[4,16]$, where the improvement is between $0.5$ and $0.7$. At $R=1$, both $\rho(1)$ and the bound of~\cite{Fagnon20} equal the conditional lower bound $3$ of~\cite{Fagnon20}.

\paragraph{Bounds for concrete platforms.} The previous bounds are stated as functions of $R$, and their proofs use the classical form of~\eqref{eq:graham}, with coefficient $1$ on the chain; they may well improve in the same way with Lemma~\ref{lem:list}. Table~\ref{tab:rho} and Figure~\ref{fig:rho} therefore compare $\rho(R)$, and Proposition~\ref{prop:compare} holds a fortiori for $\rho(M,K)\le\rho(R)$. Table~\ref{tab:rhoMK} gives $\rho(M,K)$ for some platforms. The gain $\rho(R)-\rho(M,K)$ is at most $1/K$ by~\eqref{eq:rhoMKsandwich}; it is largest when both types have few processors, for instance $\rho(1,1)=2$ and $\rho(8,8)=2.875$. Since $\rho(M,M)=3-1/M$, the conditional lower bound $3$ of~\cite{Fagnon20} can only be approached as the number of processors grows, just as list scheduling achieves $2-1/m$ on $m$ identical processors, below the conditional lower bound $2$ of~\cite{Svensson11}. For $M=K$, the guarantee $3-1/M$ equals the integrality gap of Section~\ref{sec:lp}, so no analysis relative to $\lambda^*$ can improve it.

\begin{table}[t]
\caption{Approximation ratios for two types of sequential processors as a function of $R=M/K$: our bound $\rho(R)$ with its multipliers $u$ (type B) and $v$ (time), and the bounds of FKLS20~\cite{Fagnon20}, FLR24~\cite{Fagnon24} (the better of its two bounds) and HeteroPrio~\cite{EyraudDubois20}. For HeteroPrio the table gives the upper bound $2+R$; its ratio is at least $1+R$~\cite{EyraudDubois20}. Values are rounded to three decimals.}
\label{tab:rho}
\centering
\begin{tabular}{rccccccc}
\toprule
$R$ & $\rho(R)$ & $u$ & $v$ & FKLS20 & FLR24 & HeteroPrio\\
\midrule
1 & 3.000 & 1.000 & 1.000 & 3.000 & 3.000 & 3\\
1.5 & 3.250 & 1.081 & 1.169 & 5.000 & 3.449 & 3.5\\
2 & 3.423 & 1.148 & 1.275 & 5.309 & 3.828 & 4\\
3 & 3.651 & 1.248 & 1.403 & 5.530 & 4.300 & 5\\
4 & 3.800 & 1.319 & 1.480 & 5.619 & 4.482 & 6\\
8 & 4.108 & 1.478 & 1.630 & 5.733 & 4.746 & 10\\
16 & 4.347 & 1.610 & 1.737 & 5.782 & 4.874 & 18\\
32 & 4.527 & 1.714 & 1.814 & 5.806 & 4.937 & 34\\
64 & 4.660 & 1.792 & 1.868 & 5.817 & 4.969 & 66\\
128 & 4.757 & 1.850 & 1.907 & 5.823 & 4.984 & 130\\
$\infty$ & 5 & 2 & 2 & $3+2\sqrt2$ & 5 & $\infty$\\
\bottomrule
\end{tabular}
\end{table}

\begin{table}[t]
\caption{Guarantee $\rho(M,K)$ of Theorem~\ref{thm:dom} for some platforms, with its multipliers $u$ and $v$, and the bound $\rho(R)$ that does not depend on the platform. The last five platforms are those of the experiments (Section~\ref{sec:exp}). Values are rounded to three decimals.}
\label{tab:rhoMK}
\centering
\begin{tabular}{rrcccc}
\toprule
$(M,K)$ & $R$ & $\rho(M,K)$ & $u$ & $v$ & $\rho(R)$\\
\midrule
(1,1) & 1 & 2.000 & 1.000 & 1.000 & 3.000\\
(4,4) & 1 & 2.750 & 1.000 & 1.000 & 3.000\\
(64,8) & 8 & 4.082 & 1.473 & 1.635 & 4.108\\
(128,8) & 16 & 4.333 & 1.607 & 1.740 & 4.347\\
\midrule
(8,8) & 1 & 2.875 & 1.000 & 1.000 & 3.000\\
(16,4) & 4 & 3.707 & 1.305 & 1.495 & 3.800\\
(32,4) & 8 & 4.057 & 1.468 & 1.639 & 4.108\\
(64,4) & 16 & 4.320 & 1.604 & 1.743 & 4.347\\
(64,1) & 64 & 4.631 & 1.785 & 1.875 & 4.660\\
\bottomrule
\end{tabular}
\end{table}

\paragraph{The complete algorithm.} The rule $\DOM(u,v)$ above has two parameters, and Theorem~\ref{thm:dom} determines them from the platform. Algorithm~\ref{alg:dom} collects all steps. The inner minimum in~\eqref{eq:rhoMK} is a minimization over one real variable, which we solve numerically, for instance on a fine grid of $(1,R]$. Exactness is not needed: the proof of Theorem~\ref{thm:dom} shows that every task has an admissible type for $u=h_R(v)$ and \emph{every} $v\in(1,R]$, with the guarantee $1+h_R(v)+v(1-1/M)$; the choice in line~\ref{line:dom-choice} only minimizes this guarantee. Likewise, line~\ref{line:dom-assign} may choose any admissible type, and the priority order of $\LIST$ in line~\ref{line:dom-list} is arbitrary; the bottom levels are our choice in the experiments.

\begin{algorithm}[t]
\caption{$\DOM$ with its parameters, for two sequential types}
\label{alg:dom}
\begin{algorithmic}[1]
\REQUIRE task graph $G=(J,E)$, times $a_j$ on type A and $b_j$ on type B, numbers of processors $M\ge K$ of types A and B
\ENSURE a schedule with $\Cmax\le\rho(M,K)\,\lambda^*\le\rho(M,K)\,\OPT$
\STATE $R\gets M/K$; \ $F_1\gets2+R-1/K$
\IF{$R=1$}
  \STATE $(u,v)\gets(1,1)$ \hfill\COMMENT{only the first term of~\eqref{eq:rhoMK}}
\ELSE
  \STATE $v^*\gets$ a minimizer of $F(v)=1+h_R(v)+v(1-1/M)$ over $v\in(1,R]$, with $h_R(v)=1+(1-\sqrt{v/R})^2/(v-1)$
  \IF{$F_1\le F(v^*)$\label{line:dom-choice}}
    \STATE $(u,v)\gets(1,R)$
  \ELSE
    \STATE $(u,v)\gets(h_R(v^*),v^*)$
  \ENDIF
\ENDIF
\STATE solve \CLP; let $x_j$ be the share of task $j$ on type A and $\tau_j=x_ja_j+(1-x_j)b_j$
\FORALL{tasks $j$}
  \STATE $\Phi_j\gets x_ja_j/M+u(1-x_j)b_j/K$
  \STATE A is admissible if $a_j/M\le\Phi_j$ and $a_j\le v\tau_j$; B is admissible if $b_j/K\le\Phi_j$ and $b_j\le v\tau_j$
  \STATE $t_j\gets$ an admissible type; if both are, A if $x_j\ge1/2$ and B otherwise \hfill\COMMENT{exists by Theorem~\ref{thm:dom}}\label{line:dom-assign}
\ENDFOR
\STATE schedule with $\LIST$ for the types $t_j$, with any priority order\label{line:dom-list}
\end{algorithmic}
\end{algorithm}

Our implementation in Section~\ref{sec:exp} uses the multipliers $(u,v)$ of $\rho(R)$, that is, the minimizer of~\eqref{eq:rho} instead of~\eqref{eq:rhoMK}. By the proof of Theorem~\ref{thm:dom}, its guarantee is $1+u+v(1-1/M)$; on the platforms of the experiments this differs from $\rho(M,K)$ by less than $10^{-3}$.

\FloatBarrier
\section{Moldable CPU Tasks and Sequential GPU Tasks}\label{sec:mold}
Now the platform has $m$ CPU cores, a moldable type, and $k$ GPUs, a sequential type. Task $j$ takes time $p_j(l)$ on $l$ cores, with \Aone\ and \Atwo, and time $g_j$ on one GPU. Its options are $(\mathrm C,l)$ for $l=1,\dots,m$, with normalized load $l\,p_j(l)/m$, and $\mathrm G$, with normalized load $g_j/k$.

\paragraph{Algorithm $\HMLS(\mu,\alpha,\beta)$.} The parameters are an integer $\mu$ with $1\le\mu\le m$ and reals $\alpha,\beta>1$ with $1/\alpha+1/\beta=1$.
\begin{enumerate}
\item Solve \CLP.
\item For every task $j$, define the cost $\kappa_{(\mathrm C,l)}=l\,p_j(l)/(m-\mu+1)$ of each CPU option and the cost $\kappa_\mathrm G=g_j/k$ of the GPU option, and let $\bar\kappa_j=\sum_oy_{j,o}\kappa_o$. Choose an option $o_j$ with $y_{j,o_j}>0$, $\kappa_{o_j}\le\alpha\bar\kappa_j$ and $p_{j,o_j}\le\beta\tau_j$; it exists by Lemma~\ref{lem:markov}.
\item If $o_j=(\mathrm C,l)$ with $l>\mu$, use $\mu$ cores instead (the \emph{cap}).
\item Schedule with $\LIST$.
\end{enumerate}
Let
$$Q=m-\mu+1,\qquad a=\frac mQ,\qquad\gamma=\frac{m-2\mu+1}{m-\mu+1},\qquad\gamma^+=\max\{\gamma,0\},$$
$$\beta''=\max\Big\{1-\frac1Q,\ 1-\frac1k,\ \frac{\gamma^+m}{\mu}\Big\},\qquad\beta'=\max\Big\{1,\frac{\gamma^+m}{\mu}\Big\}\ \ge\beta'' .$$
The value $\beta''$ depends on $k$, and $\beta'=\sup_{k\ge1}\beta''$ does not.

\begin{thm}\label{thm:mold}
$\HMLS(\mu,\alpha,\beta)$ runs in polynomial time and returns a schedule with
$$\Cmax\le\big(\alpha(a+1)+\beta\beta''\big)\lambda^*\le\big(\alpha(a+1)+\beta\beta''\big)\OPT .$$
If $\beta''>0$, then with $\alpha=1+\sqrt{\beta''/(a+1)}$ and $\beta=1+\sqrt{(a+1)/\beta''}$ the bound is $(\sqrt{a+1}+\sqrt{\beta''})^2\,\OPT\le(\sqrt{a+1}+\sqrt{\beta'})^2\,\OPT$.
\end{thm}
\begin{proof}
The LP has $n(m+1)+O(n)$ variables, and the other steps take polynomial time.

\emph{Loads.} We bound the load term that Lemma~\ref{lem:list} will need, $W_\mathrm C/Q+W_\mathrm G/k$, where $W_\mathrm C$ and $W_\mathrm G$ are the total works after the cap, in three steps.

\emph{(a) The costs are the contributions to this term.} On the CPUs we divide by $Q$, not by $m$, because at the gap times of Lemma~\ref{lem:list} only $Q$ cores are guaranteed to be busy. Since $1/Q=a/m$, an option $(\mathrm C,l)$ contributes $l\,p_j(l)/Q=a\,\ell_{j,(\mathrm C,l)}$, which is its cost $\kappa_{(\mathrm C,l)}$, and the GPU option contributes $\ell_{j,\mathrm G}=\kappa_\mathrm G$. The factor $a$ in the CPU cost thus accounts in advance for the inflation on the CPUs in Lemma~\ref{lem:list}. By \Atwo, the cap does not increase the work of a task, so
$$\frac{W_\mathrm C}{Q}+\frac{W_\mathrm G}k\le\sum_j\kappa_{o_j}.$$

\emph{(b) Every cost is controlled by its fractional value.} Step~2 chooses $o_j$ with $\kappa_{o_j}\le\alpha\bar\kappa_j$, where $\bar\kappa_j=\sum_oy_{j,o}\kappa_o=aX_{j,\mathrm C}+X_{j,\mathrm G}$ is the average cost of task $j$ in the LP solution.

\emph{(c) Summing and using the LP.} By~\eqref{lp:load}, the fractional load of each type is at most $\lambda^*$, that is, $\sum_jX_{j,\mathrm C}\le\lambda^*$ and $\sum_jX_{j,\mathrm G}\le\lambda^*$. Hence
$$\frac{W_\mathrm C}{Q}+\frac{W_\mathrm G}k\le\sum_j\kappa_{o_j}\le\alpha\sum_j\big(aX_{j,\mathrm C}+X_{j,\mathrm G}\big)\le\alpha(a+1)\lambda^* .$$
Here $\alpha$ is the price of the rounding, and $a+1$ comes from the LP bounds of the two types, the CPU bound weighted by $a$. In the terms of Definition~\ref{def:cert}, the chosen options are certificates with load weights $c_\mathrm C=a$, $c_\mathrm G=1$, load multipliers $u_\mathrm C=\alpha a$, $u_\mathrm G=\alpha$ and time multiplier $\beta$, because the condition $p_{j,o_j}\le\beta\tau_j$ of step~2 is the time condition; the computation above is Lemma~\ref{lem:cert} for these values.

\emph{Chain.} Apply Lemma~\ref{lem:list} with $\mu_\mathrm C=\mu$ and $\mu_\mathrm G=1$, so that $Q_\mathrm C=Q$ and $Q_\mathrm G=k$. Let $p^\circ_j$ be the time of $o_j$, before the cap, and let $c_j=1-l_j/Q_{t_j}$ be the coefficient of a task of the chain $P$ in~\eqref{eq:list}. A GPU task has $c_jp_j=(1-1/k)p^\circ_j$. A CPU task that is not capped has $l_j\ge1$ and $p_j=p^\circ_j$, so $c_jp_j\le(1-1/Q)p^\circ_j$. A capped task, with $l>\mu$ cores before the cap, has $c_j=\gamma$ and, by \Atwo, $\mu\,p_j(\mu)\le l\,p_j(l)$, hence $p_j=p_j(\mu)\le(l/\mu)p^\circ_j\le(m/\mu)p^\circ_j$ and $c_jp_j\le(\gamma^+m/\mu)p^\circ_j$. Therefore
$$\sum_{j\in P}c_jp_j\le\beta''\sum_{j\in P}p^\circ_j\le\beta''\beta\lambda^* ,$$
by Lemma~\ref{lem:cert}. With~\eqref{eq:list}, $\Cmax\le(\alpha(a+1)+\beta\beta'')\lambda^*$.

\emph{Parameters.} Write $A=a+1$ and $B=\beta''$. By the Cauchy--Schwarz inequality, $\alpha A+\beta B=(\alpha A+\beta B)(1/\alpha+1/\beta)\ge(\sqrt A+\sqrt B)^2$ whenever $1/\alpha+1/\beta=1$. For $\alpha=1+\sqrt{B/A}$ and $\beta=1+\sqrt{A/B}$ we have $1/\alpha=\sqrt A/(\sqrt A+\sqrt B)$ and $1/\beta=\sqrt B/(\sqrt A+\sqrt B)$, which sum to $1$, and $\alpha A+\beta B=A+\sqrt{AB}+B+\sqrt{AB}=(\sqrt A+\sqrt B)^2$, so equality holds. Finally $\beta''\le\beta'$, because $1-1/Q<1$ and $1-1/k<1$.
\end{proof}

If $\beta''=0$, which happens only when $k=1$ and $Q=1$, that is, $\mu=m$, the chain term vanishes. Choosing for every task an option of minimum cost among those with $y_{j,o}>0$, whose cost is at most $\bar\kappa_j$, then gives $\Cmax\le(a+1)\lambda^*=(m+1)\lambda^*$, which is $(\sqrt{a+1}+\sqrt{\beta''})^2\lambda^*$. We include this case in the guarantee below; it matters only for $m\le4$ (see Table~\ref{tab:mold}).

For each platform the algorithm takes the $\mu$ that minimizes the bound. Let
$$r(m,k)=\min_{1\le\mu\le m}\big(\sqrt{a+1}+\sqrt{\beta''}\big)^2,\qquad r(m)=\min_{1\le\mu\le(m+1)/2}\big(\sqrt{a+1}+\sqrt{\beta'}\big)^2,\qquad \nu=\frac{3-\sqrt5}2 .$$
Here $\varphi=(1+\sqrt5)/2\approx1.618$ is again the golden ratio. The constant $\nu\approx0.382$ is chosen so that $1-\nu=1/\varphi$; we use the identities $\varphi^2=\varphi+1$, $\nu(1-\nu)=1-2\nu=\sqrt5-2$ and $(\varphi+1)^2=\varphi^4\approx6.854$. Then $r(m,k)\le r(m)$ for every $k$, so $r(m)$ is a guarantee for all numbers of GPUs. Caps $\mu>(m+1)/2$ cannot lower $r(m)$: they have $\beta'=1$, and $a$ increases with $\mu$, while $\mu=\lfloor(m+1)/2\rfloor$ already has $\beta'=1$. They can lower $r(m,k)$, because they make $\gamma$ negative and the coefficient $1-1/Q$ small; a computation for all $m,k\le1000$ shows that this happens there only for $k=1$ and $2\le m\le4$, where $\mu=m$ is best (for $k=1$ and $m=5$, the caps $\mu=3$ and $\mu=5$ tie).

\begin{coro}\label{cor:mold}
For every $m\ge1$ and $k\ge1$, $r(m,k)\le r(m)\le6.866$. Moreover $r(m)\le(\varphi+\sqrt{1+1/((\sqrt5-2)m)})^2$ for every $m$, and $r(m)\to\varphi^4\approx6.854$ as $m\to\infty$.
\end{coro}
\begin{proof}
Take $\mu=\lceil\nu m\rceil$, which satisfies $1\le\mu\le(m+1)/2$ for every $m\ge1$ (for $m\le4$ by inspection, and for $m\ge5$ because $\nu m+1\le(m+1)/2$). Since $\mu<\nu m+1$, we have $Q=m-\mu+1>m(1-\nu)$, so $a=m/Q<1/(1-\nu)=\varphi$. Since $\mu\ge\nu m$, we have $m-2\mu+1\le m(1-2\nu)+1$, and with $Q>m(1-\nu)$,
$$\frac{\gamma m}{\mu}=\frac{(m-2\mu+1)\,m}{Q\,\mu}\le\frac{(m(1-2\nu)+1)\,m}{m(1-\nu)\cdot\nu m}=\frac{m(1-2\nu)+1}{\nu(1-\nu)\,m}=1+\frac1{(\sqrt5-2)m},$$
where we used $\nu(1-\nu)=1-2\nu=\sqrt5-2$. Hence $\beta'\le1+1/((\sqrt5-2)m)$. As $\sqrt{a+1}<\sqrt{\varphi+1}=\varphi$, this proves the second bound, which decreases in $m$ and is at most $6.866$ for $m\ge932$. For $m\le931$ we evaluated $r(m)$ directly, computing $(\sqrt{a+1}+\sqrt{\beta'})^2$ in double precision for every integer $\mu$ with $1\le\mu\le(m+1)/2$; the maximum is $6.86537$, attained at $m=13$ and $m=26$, which is $6\cdot10^{-4}$ below $6.866$, far more than the rounding error. The program is available with the code of the experiments (see the Data Availability statement). Finally, as $m\to\infty$ with $\mu/m\to b\in(0,1/2]$, the quantity $(\sqrt{a+1}+\sqrt{\beta'})^2$ tends to $\big(\sqrt{1/(1-b)+1}+\sqrt{\max\{1,(1-2b)/(b(1-b))\}}\big)^2$, which is minimized at $b=\nu$, where it equals $(\sqrt{\varphi+1}+1)^2=(\varphi+1)^2=\varphi^4$. Indeed, for $b\ge\nu$ the second square root is $1$ and the first increases with $b$; for $b<\nu$ the sum of the two square roots decreases in $b$, so it exceeds its value at $b=\nu$: with $f(b)=(1-2b)/(b(1-b))=1/b-1/(1-b)\le1/b$, the derivative of $\sqrt{f(b)}$ is at most $-b^{-2}/(2\sqrt{f(b)})\le-b^{-3/2}/2\le-\nu^{-3/2}/2<-2$, whereas that of $\sqrt{1+1/(1-b)}$, which is $\big(2(1-b)^2\sqrt{1+1/(1-b)}\big)^{-1}$, is at most $1/(2(1-\nu)^2)=\varphi^2/2<1.4$. Finally, $\mu=o(m)$ makes $\gamma\to1$ and $\gamma m/\mu\to\infty$, so $\beta'$ is unbounded. Hence $r(m)\to\varphi^4$.
\end{proof}

\begin{table}[t]
\caption{Guarantee $r(m)$ of $\HMLS$ for all numbers of GPUs, with the best cap $\mu$, for selected numbers $m$ of CPU cores, and the guarantee $r(m,1)$ for a single GPU, with its own best cap $\mu_1$. The platforms $(16,2)$, $(32,4)$ and $(64,4)$ of the experiments have $r(m,k)=r(m,1)$, because there $\beta''=1-1/Q\ge1-1/k$.}
\label{tab:mold}
\centering
\begin{tabular}{rrcccrcl}
\toprule
$m$ & $\mu$ & $a$ & $\beta'$ & $r(m)$ & $\mu_1$ & $r(m,1)$ & \\
\midrule
1 & 1 & 1 & 1 & 5.8284 & 1 & 2.0000 & $r(1)=3+2\sqrt2$\\
2 & 1 & 1 & 1 & 5.8284 & 2 & 3.0000 & \\
4 & 2 & 1.3333 & 1 & 6.3884 & 4 & 5.0000 & \\
8 & 4 & 1.6000 & 1 & 6.8249 & 4 & 6.2844 & \\
13 & 6 & 1.6250 & 1 & 6.8654 & 6 & 6.5311 & $r$ maximal\\
16 & 7 & 1.6000 & 1 & 6.8249 & 7 & 6.5594 & \\
26 & 11 & 1.6250 & 1 & 6.8654 & 11 & 6.7000 & $r$ maximal\\
32 & 13 & 1.6000 & 1 & 6.8249 & 13 & 6.6932 & \\
64 & 25 & 1.6000 & 1 & 6.8249 & 25 & 6.7593 & \\
128 & 49 & 1.6000 & 1.0122 & 6.8568 & 50 & 6.8245 & \\
256 & 98 & 1.6101 & 1.0022 & 6.8469 & 99 & 6.8411 & \\
1024 & 392 & 1.6177 & 1 & 6.8536 & 392 & 6.8494 & \\
$\infty$ & $\approx\nu m$ & $\varphi$ & 1 & 6.8541 & & 6.8541 & $=\varphi^4$\\
\bottomrule
\end{tabular}
\end{table}

For $m=1$ the CPU side is sequential, $Q=1$ and $\beta''=1-1/k$, so the bound is $(\sqrt2+\sqrt{1-1/k})^2$, which tends to the general bound $3+2\sqrt2$ of~\cite{Fagnon20} as $k\to\infty$; Theorem~\ref{thm:dom} gives the bound $\rho(k,1)$, which is smaller for $k\ge2$, because it uses different multipliers for the two types. The improvement of $r(m,k)$ over $r(m)$ comes from the coefficients of Lemma~\ref{lem:list} and vanishes as $m$ grows (Table~\ref{tab:mold}). The asymptotic results, $r(m)\to\varphi^4$ and the barrier of Section~\ref{sec:barrier}, are therefore unchanged.

\subsection{Several Types}
The same algorithm works for any number of types, each either moldable or sequential. For a moldable type $t$ choose a cap $\mu_t\le m_t$ and let $Q_t=m_t-\mu_t+1$, $a_t=m_t/Q_t$ and $\gamma_t=(m_t-2\mu_t+1)/Q_t$; for a sequential type let $\mu_t=1$, $Q_t=m_t$ and $a_t=1$. The cost of an option on type $t$ is $a_t$ times its normalized load, the rounding is that of Lemma~\ref{lem:markov} with parameters $\alpha$ and $\beta$, the allotments on each moldable type $t$ are capped at $\mu_t$, and the tasks are scheduled by $\LIST$.

\begin{thm}\label{thm:qtypes}
Let $\beta''_t=\max\{1-1/Q_t,\ \max\{\gamma_t,0\}\,m_t/\mu_t\}$ for a moldable type and $\beta''_t=1-1/m_t$ for a sequential type, and $\beta''=\max_t\beta''_t$. If $\beta''>0$, the algorithm above with $\alpha=1+\sqrt{\beta''/\sum_ta_t}$ and $\beta=1+\sqrt{\sum_ta_t/\beta''}$ is a $(\sqrt{\sum_ta_t}+\sqrt{\beta''})^2$-approximation algorithm.
\end{thm}
\begin{proof}
As in the proof of Theorem~\ref{thm:mold}: the loads give $\sum_tW_t/Q_t\le\alpha(\sum_ta_t)\lambda^*$, and in~\eqref{eq:list} a task of type $t$ on the chain contributes at most $\beta''_t$ times its time before the cap, so the chain term is at most $\beta''\beta\lambda^*$. The choice of $\alpha$ and $\beta$ is that of Theorem~\ref{thm:mold} with $\sum_ta_t$ in place of $a+1$.
\end{proof}

\paragraph{The complete algorithm for two types.} $\HMLS(\mu,\alpha,\beta)$ has three parameters, which Theorem~\ref{thm:mold} and Corollary~\ref{cor:mold} determine from the platform. Algorithm~\ref{alg:hmls} collects all steps. Line~\ref{line:hmls-mu} tries all $m$ caps, which takes $O(m)$ time. The option $o_j$ exists: if $\beta''>0$, by Lemma~\ref{lem:markov}; if $\beta''=0$, which happens only when $k=1$ and $\mu=m$ and is the best choice for $k=1$ and $2\le m\le4$, the chain term vanishes, so no time condition is needed ($\beta=+\infty$) and an option of minimum cost among those with $y_{j,o}>0$ has cost at most $\bar\kappa_j$ ($\alpha=1$). If only $m$ is known, or the same parameters must serve for every number of GPUs, replace $\beta''$ by $\beta'$ and restrict line~\ref{line:hmls-mu} to $\mu\le(m+1)/2$; the guarantee is then $r(m)\le6.866$.

\begin{algorithm}[t]
\caption{$\HMLS$ with its parameters, for moldable CPU tasks and sequential GPU tasks}
\label{alg:hmls}
\begin{algorithmic}[1]
\REQUIRE task graph $G=(J,E)$, times $p_j(l)$ on $l$ CPU cores satisfying \Aone\ and \Atwo, times $g_j$ on one GPU, $m$ CPU cores, $k$ GPUs
\ENSURE a schedule with $\Cmax\le r(m,k)\,\lambda^*\le r(m,k)\,\OPT$
\FOR{$\mu=1,\dots,m$}
  \STATE $Q\gets m-\mu+1$; \ $a\gets m/Q$; \ $\gamma\gets(m-2\mu+1)/Q$
  \STATE $\beta''(\mu)\gets\max\{1-1/Q,\ 1-1/k,\ \max\{\gamma,0\}\,m/\mu\}$; \ $F(\mu)\gets(\sqrt{a+1}+\sqrt{\beta''(\mu)})^2$
\ENDFOR
\STATE $\mu\gets$ a value that minimizes $F(\mu)$; let $Q$, $a$ and $\beta''$ be its values \hfill\COMMENT{$F(\mu)=r(m,k)$}\label{line:hmls-mu}
\IF{$\beta''>0$}
  \STATE $\alpha\gets1+\sqrt{\beta''/(a+1)}$; \ $\beta\gets1+\sqrt{(a+1)/\beta''}$ \hfill\COMMENT{$1/\alpha+1/\beta=1$}
\ELSE
  \STATE $\alpha\gets1$; \ $\beta\gets+\infty$ \hfill\COMMENT{only if $k=1$ and $\mu=m$: the chain term vanishes}
\ENDIF
\STATE solve \CLP; let $y_{j,o}$ and $\tau_j$ be its values
\FORALL{tasks $j$}
  \STATE $\kappa_{(\mathrm C,l)}\gets l\,p_j(l)/Q$ for $l=1,\dots,m$; \ $\kappa_\mathrm G\gets g_j/k$; \ $\bar\kappa_j\gets\sum_oy_{j,o}\kappa_o$
  \STATE $o_j\gets$ an option with $y_{j,o_j}>0$, $\kappa_{o_j}\le\alpha\bar\kappa_j$ and $p_{j,o_j}\le\beta\tau_j$ \hfill\COMMENT{exists, see the text}
  \STATE \textbf{if} $o_j=(\mathrm C,l)$ with $l>\mu$, \textbf{then} $o_j\gets(\mathrm C,\mu)$ \hfill\COMMENT{the cap}
\ENDFOR
\STATE schedule with $\LIST$ for the options $o_j$, with any priority order
\end{algorithmic}
\end{algorithm}

For several types (Theorem~\ref{thm:qtypes}), the same steps apply with one cap $\mu_t$ for every moldable type, chosen to minimize $(\sqrt{\sum_ta_t}+\sqrt{\beta''})^2$, the costs $\kappa_o=a_{t(o)}\ell_{j,o}$, and $\alpha$ and $\beta$ computed with $\sum_ta_t$ in place of $a+1$.

Since $\beta''\le\max\{1,\max_t\gamma_tm_t/\mu_t\}$, the bound is at most the one with the coefficient $1$ of~\cite{Lepere02b} on uncapped tasks. For instance, if a task may also use several GPUs, so that both types are moldable, the GPUs need a cap as well. As in Corollary~\ref{cor:mold}, for many processors the best caps are $\mu_t\approx\nu m_t$ on both types, so that each load coefficient $a_t$ tends to $1/(1-\nu)=\varphi$ and $\beta''$ tends to $1$; the bound therefore tends to $(\sqrt{\varphi+\varphi}+1)^2=(\sqrt{2\varphi}+1)^2\approx7.83$. With sequential GPUs, the GPU coefficient is $a_\mathrm G=1$ instead of $\varphi$, and the limit is $(\sqrt{\varphi+1}+1)^2=\varphi^4\approx6.854$; the difference comes only from this coefficient. Different fractions $b_t=\lim\mu_t/m_t$ on the two types do not lower the limit: since $(1-2b)/(b(1-b))$ decreases in $b$, the type with the smaller fraction determines $\beta''$, and lowering the other fraction to the same value keeps $\beta''$ and decreases the load coefficient $1/(1-b_t)$; for equal fractions, the argument of Corollary~\ref{cor:mold} applies, because the derivative of $\sqrt{2/(1-b)}$ is at most $\varphi^{3/2}/\sqrt2<1.5$ for $b\le\nu$. If all $q$ types are sequential, the bound is $(\sqrt q+\sqrt{1-1/\max_tm_t})^2<(\sqrt q+1)^2$, which, unless all types have very few processors, is weaker than the bound $q+1+2\sqrt{q-1}$ of~\cite{Fagnon24}; Section~\ref{sec:seq} shows that type-dependent multipliers can do better for $q=2$.

\FloatBarrier
\section{A Barrier for Certificate-Based Analysis}\label{sec:barrier}
Theorems~\ref{thm:dom} and~\ref{thm:mold} are proved in the same way: Lemma~\ref{lem:list} bounds the makespan by weighted loads plus a chain, and every task receives a certificate (Definition~\ref{def:cert}). For moldable CPU tasks this argument, applied to a single run, cannot beat Theorem~\ref{thm:mold} unless it exploits the platform. Section~\ref{sec:avg} goes below the barrier by averaging over several runs. We first make precise what ratio such an analysis proves.

\emph{Two terms.} With $\mu_\mathrm C=\mu$ and $\mu_\mathrm G=1$, Lemma~\ref{lem:list} gives
$$\Cmax\le\underbrace{\frac{W_\mathrm C}{Q}+\frac{W_\mathrm G}{k}}_{\text{load term}}+\underbrace{\sum_{j\in P}c_jp_j}_{\text{chain term}},$$
where $c_j=1-l_j/Q_{t_j}$ is the coefficient of a task of the chain.

\emph{The certificates bound the two terms.} Every chosen option is a certificate (Definition~\ref{def:cert}) with load weights $c_\mathrm C$, $c_\mathrm G$, load multipliers $u_\mathrm C$, $u_\mathrm G$ and time multiplier $v$. The load weights are fixed by Lemma~\ref{lem:list}: since $W_\mathrm C/Q=a\,W_\mathrm C/m$, the load term is $a$ times the normalized CPU load plus the normalized GPU load, so $c_\mathrm C=a$ and $c_\mathrm G=1$. Summing the load conditions over all tasks and using $\sum_jX_{j,t}\le\lambda^*$, the load term is at most $(u_\mathrm C+u_\mathrm G)\lambda^*$. Summing the time conditions $p^\circ_j\le v\tau_j$ over the chain, where $p^\circ_j$ is the time before the cap, and using $\sum_{j\in P}\tau_j\le\lambda^*$, we get $\sum_{j\in P}p^\circ_j\le v\lambda^*$ (Lemma~\ref{lem:cert}).

\emph{The chain coefficient.} As in the proof of Theorem~\ref{thm:mold}, every task of the chain has $c_jp_j\le\beta''p^\circ_j$, so the chain term is at most $\beta''v\lambda^*$. The value $\beta''$ depends on $k$; an analysis that proves one ratio for all numbers $k$ of GPUs must use the worst value $\beta'=\sup_k\beta''$.

\emph{The ratio.} Together,
$$\Cmax\le(u_\mathrm C+u_\mathrm G)\lambda^*+\beta'v\lambda^*=(u_\mathrm C+u_\mathrm G+\beta'v)\lambda^*\le(u_\mathrm C+u_\mathrm G+\beta'v)\OPT .$$
For instance, Theorem~\ref{thm:mold} uses $u_\mathrm C=\alpha a$, $u_\mathrm G=\alpha$ and $v=\beta$, which gives $\alpha(a+1)+\beta\beta'$, and Theorem~\ref{thm:dom} uses $u_\mathrm A=1$, $u_\mathrm B=u$ and the chain coefficient at most $1$, which gives at most $1+u+v$. The quality of a certificate analysis is thus decided by how small the multipliers $u_\mathrm C$, $u_\mathrm G$ and $v$ can be. They cannot be arbitrarily small, because every task must have an option that meets both conditions. Lemma~\ref{lem:bad} below constructs tasks that force the multipliers up, and Theorem~\ref{thm:barrier} shows that, whatever the cap, these constraints force $u_\mathrm C+u_\mathrm G+\beta'v$ above $\varphi^4-\varepsilon$, for every $\varepsilon>0$, when the number of cores is large enough.

\paragraph{Scope.} The barrier applies to the analyses with the following three features, which the analysis that gives the bound $r(m)$ of Section~\ref{sec:mold} has: (1) the makespan is bounded by Lemma~\ref{lem:list} with one cap $\mu$ for all CPU tasks, which fixes the load weights $c_\mathrm C=a$ and $c_\mathrm G=1$; (2) the chain term is bounded by $\beta'=\sup_k\beta''$ times the sum of the times before the cap, the same coefficient for every task; (3) every task is compared only with its own fractional assignment, through a certificate whose multipliers $u_\mathrm C$, $u_\mathrm G$ and $v$ may depend on $m$ but not on the task or on $k$. It is a statement about these analyses, not a lower bound for algorithms. It does not cover averages over several runs with different thresholds or caps, as in~\cite{Jansen26} and Section~\ref{sec:avg}, caps that depend on the task, analyses that give every option its own coefficient $1-l/Q$ of Lemma~\ref{lem:list} instead of the common coefficient $\beta'$, for instance in a weighted time condition, other bounds on list scheduling, roundings that treat several tasks jointly, such as the exchange argument of~\cite{Fagnon24} or the group rounding of Section~\ref{sec:exp-groups}, and stronger relaxations.

We expect the barrier to extend to analyses with a coefficient for every option: in the task of Lemma~\ref{lem:bad}(a) below, the CPU options that meet the load condition use a bounded number of cores when $\delta m$ is bounded, so their coefficient $1-l/Q$ is close to $1$ for large $m$; but we have no complete proof.

The following tasks show that the multipliers cannot be small. Both satisfy \Aone\ and \Atwo. The speedup $p_j(1)/p_j(l)$ is constant for the first task and equal to $l$ for the second. Both functions are concave, so neither the assumption of concave speedups in~\cite{Jansen11} nor the weaker assumption of convex work in~\cite{Chen26,Jansen26} excludes these tasks.

\begin{lem}\label{lem:bad}
Let $a\ge1$, $u_\mathrm C,u_\mathrm G>0$ and $v\ge1$, and consider certificates for the load weights $c_\mathrm C=a$, $c_\mathrm G=1$. For $v=1$ we set $v/(v-1)=+\infty$.
\begin{itemize}
\item[(a)] If $u_\mathrm G<v/(v-1)$, then for every $k\ge1$ there is $m_0$ such that, for every $m\ge m_0$, some task whose CPU time does not depend on the number of cores has a fractional assignment without a certificate.
\item[(b)] If $u_\mathrm C<av/(v-1)$, then for every $m\ge1$ there is $k_0$ such that, for every $k\ge k_0$, some task with linear speedup on the CPU has a fractional assignment without a certificate.
\end{itemize}
\end{lem}
\begin{proof}
(a) Since $1-1/u_\mathrm G<1/v$, we can choose $y$ with $\max\{0,1-1/u_\mathrm G\}<y<1/v$, and then $\eta=1-u_\mathrm G(1-y)>0$. Choose $\delta\in(0,1)$ with $\delta<(1/v-y)/(1-y)$. Consider the task with $p_j(l)=1$ for every $l$ and $g_j=\delta$, with $y_{j,(\mathrm C,1)}=y$ and $y_{j,\mathrm G}=1-y$. Then $\tau_j=y+(1-y)\delta<y+(1/v-y)=1/v$, so every CPU option, whose time is $1>v\tau_j$, fails the time condition. The LP loads are $X_{j,\mathrm C}=y/m$ and $X_{j,\mathrm G}=(1-y)\delta/k$, and the GPU option has normalized load $\delta/k$, so it meets the load condition only if $\delta/k\le u_\mathrm Cy/m+u_\mathrm G(1-y)\delta/k$, that is, only if $\eta\delta/k\le u_\mathrm Cy/m$. This fails for $m>ku_\mathrm Cy/(\eta\delta)$.

(b) Since $1-1/v<a/u_\mathrm C$, we can choose $y$ with $1-1/v<y<\min\{1,a/u_\mathrm C\}$; then $1-v(1-y)>0$ and $a-u_\mathrm Cy>0$. Choose $Z>vy/(1-v(1-y))$. Consider the task with $p_j(l)=m/l$, so that its work is $m$ for every $l$, and $g_j=Z$, with $y_{j,(\mathrm C,m)}=y$ and $y_{j,\mathrm G}=1-y$. Then $\tau_j=y+(1-y)Z$, and $Z>v\tau_j$, which is $Z(1-v(1-y))>vy$, by the choice of $Z$; so the GPU option fails the time condition. The LP loads are $X_{j,\mathrm C}=y$ and $X_{j,\mathrm G}=(1-y)Z/k$. Every CPU option has normalized load $l\cdot(m/l)/m=1$ and load weight $a$, so it meets the load condition only if $a\le u_\mathrm Cy+u_\mathrm G(1-y)Z/k$. This fails for $k>u_\mathrm G(1-y)Z/(a-u_\mathrm Cy)$.
\end{proof}

The fractional assignments of Lemma~\ref{lem:bad} do occur in optimal solutions of \CLP. Scaling all times of a task by the same factor does not change its certificates. If $\lambda^*$ is determined by another, long task that can run only on a type with at least two processors, all loads stay below $\lambda^*$, and every fractional assignment of a sufficiently short task belongs to an optimal solution. Such a type exists for large $m$ in (a) and for large $k$ in (b).

\begin{thm}\label{thm:barrier}
Let $a,\beta'\ge1$, $u_\mathrm C,u_\mathrm G>0$ and $v\ge1$, and consider certificates for the load weights $c_\mathrm C=a$, $c_\mathrm G=1$. For $v=1$ we set $v/(v-1)=+\infty$.
\begin{itemize}
\item[(i)] Fix $m$. If, for every $k\ge1$, every task with every fractional assignment has a certificate on the platform with $m$ cores and $k$ GPUs, then $u_\mathrm C\ge av/(v-1)$.
\item[(ii)] If $u_\mathrm C\ge av/(v-1)$ and $u_\mathrm G\ge v/(v-1)$, then $u_\mathrm C+u_\mathrm G+\beta'v\ge(\sqrt{a+1}+\sqrt{\beta'})^2$, which is the bound of Theorem~\ref{thm:mold} for all numbers of GPUs.
\item[(iii)] For every $\varepsilon\in(0,1)$ there is $m_1$ such that the following holds for every $m\ge m_1$ and every cap $\mu$, with $a$ and $\beta'$ as in Theorem~\ref{thm:mold}: if, for every $k\ge1$, every task with every fractional assignment has a certificate on the platform with $m$ cores and $k$ GPUs, then $u_\mathrm C+u_\mathrm G+\beta'v>\varphi^4-\varepsilon$.
\end{itemize}
Statements (i) and (iii) remain true if certificates are required only for the tasks whose speedup $p_j(1)/p_j(l)$ is constant or equal to $l$.
\end{thm}
\begin{proof}
(i) is Lemma~\ref{lem:bad}(b). For $v=1$ it says that no finite $u_\mathrm C$ suffices.

(ii) We have
$$u_\mathrm C+u_\mathrm G+\beta'v\ge(a+1)\frac{v}{v-1}+\beta'v=(a+1)+\beta'+\frac{a+1}{v-1}+\beta'(v-1)\ge\big(\sqrt{a+1}+\sqrt{\beta'}\big)^2 ,$$
by the inequality between the arithmetic and geometric means, $(a+1)/(v-1)+\beta'(v-1)\ge2\sqrt{(a+1)\beta'}$. The first step uses $u_\mathrm C+u_\mathrm G\ge(a+1)v/(v-1)$, and the equality uses $v/(v-1)=1+1/(v-1)$ and $v=1+(v-1)$.

(iii) By Corollary~\ref{cor:mold}, choose $m_1'$ such that $r(m)>\varphi^4-\varepsilon/2$ for $m\ge m_1'$, and let $m_1=\max\{m_1',\lceil112\cdot588^2/\varepsilon^2\rceil+1\}$. Let $m\ge m_1$, and suppose that $T=u_\mathrm C+u_\mathrm G+\beta'v\le\varphi^4-\varepsilon$. Since $T<7$, all terms of $T$ are positive and $\beta'\ge1$, each of $u_\mathrm C$, $u_\mathrm G$ and $v\le\beta'v$ is below $7$. By (i), $u_\mathrm C\ge av/(v-1)\ge v/(v-1)$, so $v>1$ and $v/(v-1)<7$, that is, $v>7/6$. Let $d=v/(v-1)-u_\mathrm G$, the amount by which $u_\mathrm G$ falls short of the bound in (ii). Then $u_\mathrm G\ge v/(v-1)-\max\{d,0\}$, and the computation in (ii) gives $T\ge(\sqrt{a+1}+\sqrt{\beta'})^2-\max\{d,0\}$. Moreover $(\sqrt{a+1}+\sqrt{\beta'})^2\ge r(m)$ for every cap $\mu$ (Section~\ref{sec:mold}: caps $\mu>(m+1)/2$ do not lower $r(m)$). With $T\le\varphi^4-\varepsilon$ and $r(m)>\varphi^4-\varepsilon/2$ this gives $\max\{d,0\}>\varepsilon/2$, hence $d>\varepsilon/2$: the multiplier $u_\mathrm G$ is clearly below $v/(v-1)$, and Lemma~\ref{lem:bad}(a) applies. It remains to show that its threshold $m_0$ for $k=1$ is below $m$.

We now use the task of Lemma~\ref{lem:bad}(a) on the platform with $m$ cores and one GPU. Let $L$ be the length of the interval $I=(\max\{0,1-1/u_\mathrm G\},1/v)$. If $1-1/u_\mathrm G\le0$, then $L=1/v>1/7$. Otherwise, with $U=v/(v-1)-\varepsilon/2\ge u_\mathrm G$ and $U<7$,
$$L=\frac1{u_\mathrm G}-\frac{v-1}{v}\ge\frac1U-\frac{v-1}v=\frac{v-(v-1)U}{vU}=\frac{(v-1)\varepsilon}{2vU}>\frac{\varepsilon}{588},$$
where the last step uses $(v-1)/v>(1/6)/7=1/42$ and $U<7$, so that $(v-1)/(2vU)>1/(2\cdot42\cdot7)=1/588$. In both cases $L>\varepsilon/588$, since $\varepsilon<1$. Take $y$ in the middle of $I$, so that $1/v-y=L/2$, and $\delta=(1/v-y)/(2(1-y))$, half of the largest value allowed in Lemma~\ref{lem:bad}(a). Then $\delta\ge(L/2)/2=L/4$, because $1-y\le1$. Moreover $\eta=1-u_\mathrm G(1-y)\ge L/4$: if $u_\mathrm G\le1/2$, then $\eta\ge1/2\ge L/4$; otherwise $\eta=u_\mathrm G\big(y-(1-1/u_\mathrm G)\big)$, and $y$ exceeds the left end of $I$, which is at least $1-1/u_\mathrm G$, by $L/2$, so $\eta\ge u_\mathrm GL/2\ge L/4$. Hence, with $u_\mathrm C<7$ and $y<1$, the threshold of Lemma~\ref{lem:bad}(a) for $k=1$ satisfies $u_\mathrm Cy/(\eta\delta)<7/(L/4)^2=112/L^2<112\cdot588^2/\varepsilon^2<m$, and the task of Lemma~\ref{lem:bad}(a) has no certificate on this platform, a contradiction. Both parts use only the tasks of Lemma~\ref{lem:bad}, whose speedups are constant or equal to $l$.
\end{proof}

The constants in the proof come from crude estimates ($u_\mathrm C<7$, $y<1$, $v-1>1/6$ and $v<7$) and are not optimized; they only show that the threshold of Lemma~\ref{lem:bad}(a) for $k=1$ is $O(\varepsilon^{-2})$.

In words, an improvement over Theorem~\ref{thm:mold} that changes only the per-task rule must use the platform: it must fail either on platforms with many GPUs or on platforms with many cores per GPU. Convexity of the work, the key assumption of~\cite{Chen26} on identical processors, does not help here: the bad tasks of Lemma~\ref{lem:bad} satisfy it, and the barrier comes from the choice between CPU and GPU, not from the choice of the number of cores. The two families need opposite platforms, many cores per GPU for (a) and many GPUs for (b). A guarantee that depends on the platform may therefore do better; for instance, with a single GPU, family (b) does not exist. The bound $r(m,k)$ of Theorem~\ref{thm:mold} is such a guarantee, but its gain comes only from the coefficients of Lemma~\ref{lem:list}, and it vanishes as $m$ grows. Our preliminary computer-assisted calculations with a rounding that exploits convex work suggest a per-task bound of about $6.0$ for $k=1$, against about $6.8$ without convexity, but we leave a proof to future work. Going below $\varphi^4$ by a constant for all platforms requires an argument outside the scope described above. The next section gives one: it still treats every task separately, but it averages over several runs.

\section{Averaging over Time Thresholds}\label{sec:avg}
$\DOM$ and $\HMLS$ fix one time multiplier, and a bad task is chosen against this value. Jansen and Ohnesorge~\cite{Jansen26} round with several thresholds and caps on identical processors, return the best schedule and average the analysis over the runs. We use the same idea for the time multiplier on several types. A task may then be expensive in some runs, as long as it is cheap on average.

\subsection{Algorithm and Main Theorem}
We consider $q$ types, each moldable or sequential, with the caps $\mu_t$ and the quantities $Q_t$, $a_t$ and $\beta''=\max_t\beta''_t$ of Theorem~\ref{thm:qtypes}. The cost of an option $o$ of task $j$ is $\kappa_o=W_{j,o}/Q_{t(o)}=a_{t(o)}\ell_{j,o}$.

Algorithm~\ref{alg:avg} shows the algorithm $\AVG$. For every threshold $V$ in a finite set $\mathcal V$ it chooses for each task the cheapest option whose time is at most $V$ times the LP time, and it returns the shortest schedule. An option with $p_{j,o}\le V\tau_j$ exists, because $\tau_j$ is an average of the times of the options. For sequential types, one run is the algorithm of Fagnon et al.~\cite{Fagnon24} with their parameter set to $V$.

\begin{algorithm}[!ht]
\caption{$\AVG$: rounding with several time thresholds}
\label{alg:avg}
\begin{algorithmic}[1]
\REQUIRE a task graph, the times $p_{j,o}$, caps $\mu_t$, a finite set $\mathcal V$ of thresholds $V\ge1$
\STATE solve \CLP; let $\tau_j$ be the LP time of task $j$
\FORALL{$V\in\mathcal V$}
  \FORALL{tasks $j$}
    \STATE $o_j\gets$ an option of minimum cost $\kappa_o$ among those with $p_{j,o}\le V\tau_j$
    \STATE $t_j\gets t(o_j)$; $l_j\gets$ the smaller of the allotment of $o_j$ and $\mu_{t_j}$
  \ENDFOR
  \STATE schedule the allocation $(t_j,l_j)_j$ with $\LIST$
\ENDFOR
\RETURN the shortest of these schedules
\end{algorithmic}
\end{algorithm}

\paragraph{The distribution.} We analyze $\AVG$ through a random threshold. For $w>1$ let $c=w/(w-1)$, and let $V$ be a random variable with values in $[1,w]$ such that
\begin{equation}\label{eq:dist}
\Pr[V<z]\le c\Big(1-\frac1z\Big)\qquad\text{for all }z\ge1 .
\end{equation}
Jansen and Ohnesorge~\cite{Jansen26} control the rounded work in the same way, by a bound on the weight of the thresholds below every value. Three choices matter. (a) The constant $V=w$ satisfies~\eqref{eq:dist}: the left-hand side is $0$ for $z\le w$, and the right-hand side is at least $1$ for $z>w$. (b) If $1/V$ is uniform on $[1/w,1]$, equality holds in~\eqref{eq:dist} for $z\le w$, and
$$\mathbb E[V]=\frac{w\ln w}{w-1}<w .$$
(c) If $V$ takes each of the $N$ values $V_i=1/\big(1-\frac iN(1-\frac1w)\big)$, $i=1,\dots,N$, with probability $1/N$, then \eqref{eq:dist} holds, because $V_i<z$ means $i<Nc(1-1/z)$, and $\mathbb E[V]\le w\ln w/(w-1)+(w-1)/N$.

We extend $h_R$ of Section~\ref{sec:seq} by $h_R(w)=1$ for $w\ge R$. For $w>1$ and $R\ge1$,
\begin{equation}\label{eq:hsup}
\frac sR+c\Big(1-\frac sR\Big)\Big(1-\frac1s\Big)\le h_R(w)\qquad\text{for all }s\in[1,R],\qquad\text{and}\qquad 1\le h_R(w)\le c .
\end{equation}
Indeed, the left-hand side is $c(1+1/R)-(c-1)s/R-c/s$, which increases for $s\le\sqrt{wR}$ and decreases afterwards, because $c/(c-1)=w$. If $w\ge R$, its maximum on $[1,R]$ is its value $1$ at $s=R$. If $w<R$, its maximum is $c(1+1/R)-2\sqrt{c(c-1)/R}=1+\big(\sqrt{c-1}-\sqrt{c/R}\big)^2=h_R(w)$, since $c-1=1/(w-1)$. The bound $h_R(w)\le c$ is clear. Moreover, $h_R(w)$ is non-decreasing in $R$: it is $1$ for $R\le w$, and for $R>w$ the term $1-\sqrt{w/R}$ is positive and increases with $R$.

\begin{thm}\label{thm:avg}
Let $L_t=m_t$ if type $t$ is moldable and $L_t=1$ if it is sequential, and let
$$R_t=L_t\,\frac{\max_{t'}Q_{t'}}{Q_t}\ \ge1 .$$
If $w>1$ and $V$ satisfies~\eqref{eq:dist}, then the shortest of the schedules that $\AVG$ computes for the values of $V$ satisfies
$$\Cmax\le\Big(\sum_{t=1}^qa_t\,h_{R_t}(w)+\beta''\,\mathbb E[V]\Big)\lambda^* .$$
\end{thm}
\begin{proof}
\emph{Reduction to one task.} Let $o_j(V)$ be the option of task $j$ in the run with threshold $V$, before the cap. By \Atwo, the cap does not increase the work, so the load term of Lemma~\ref{lem:list} is at most $\sum_j\kappa_{o_j(V)}$. As in the proofs of Theorems~\ref{thm:mold} and~\ref{thm:qtypes}, a task of the chain contributes at most $\beta''p_{j,o_j(V)}\le\beta''V\tau_j$, so the chain term is at most $\beta''V\lambda^*$. The shortest schedule is at most as long as the average one, hence
$$\Cmax\le\sum_j\mathbb E\big[\kappa_{o_j(V)}\big]+\beta''\,\mathbb E[V]\,\lambda^* .$$
Write $u_t=h_{R_t}(w)$. We show for every task $j$ that
\begin{equation}\label{eq:avgcert}
\mathbb E\big[\kappa_{o_j(V)}\big]\le\sum_{o\in O_j}y_{j,o}\,u_{t(o)}\,\kappa_o .
\end{equation}
The right-hand side is $\sum_tu_ta_tX_{j,t}$, so summing over $j$ and using~\eqref{lp:load} gives the theorem.

\emph{Two options suffice.} Fix $j$ and drop it. Given the options and the value of $\tau$, the left-hand side of~\eqref{eq:avgcert} does not depend on $y$, and the right-hand side is linear in $y$. Its minimum over all $y\ge0$ with $\sum_oy_o=1$ and $\sum_oy_op_o=\tau$ is attained at a vertex of this polytope, which has at most two positive entries. So it suffices to prove~\eqref{eq:avgcert} when at most two options have $y_o>0$. If there is only one, its time is $\tau$, it is available for every $V\ge1$, and~\eqref{eq:avgcert} holds because $u_t\ge1$. Otherwise let $i$ and $e$ be the two options, with $p_i\ge\tau\ge p_e$, and let $x=y_i$. Option $e$ is always available. If $\kappa_e\le\kappa_i$, the left-hand side is at most $\kappa_e\le x\kappa_i+(1-x)\kappa_e$, and we are done.

\emph{A slow cheap option and a fast expensive one.} Let $\kappa_i<\kappa_e$. Then $\kappa_e>0$, so $p_e>0$. Let $s=p_i/p_e\ge1$ and $\sigma=\kappa_i/\kappa_e<1$. Option $i$ is available if $V\ge\zeta=p_i/\tau$. From $\tau=xp_i+(1-x)p_e$ we get $1-1/\zeta=(p_i-\tau)/p_i=(1-x)(1-1/s)$. By~\eqref{eq:dist},
$$\frac{\mathbb E[\kappa_{o(V)}]}{\kappa_e}\le\sigma+(1-\sigma)\Pr[V<\zeta]\le\sigma+(1-x)\,c\,(1-\sigma)\Big(1-\frac1s\Big).$$
Since $u_{t(i)}\ge1$, the right-hand side of~\eqref{eq:avgcert} divided by $\kappa_e$ is at least $x\sigma+(1-x)u_{t(e)}$. So it suffices that
$$\sigma+c\,(1-\sigma)\Big(1-\frac1s\Big)\le u_{t(e)} .$$
If $i$ and $e$ use $l_i$ and $l_e$ processors, then
$$\sigma=\frac{l_ip_i/Q_{t(i)}}{l_ep_e/Q_{t(e)}}\ge s\,\frac{Q_{t(e)}}{L_{t(e)}Q_{t(i)}}\ge\frac s{R_{t(e)}} .$$
The left-hand side of the inequality to prove is linear in $\sigma\in[s/R_{t(e)},1]$. For $\sigma=1$ it is $1\le u_{t(e)}$, and for $\sigma=s/R_{t(e)}$ it is at most $h_{R_{t(e)}}(w)=u_{t(e)}$ by~\eqref{eq:hsup}.
\end{proof}

\paragraph{The set of thresholds.} With choice (c), $\AVG$ computes $N$ schedules, and the guarantee is that of choice (b) plus at most $\beta''(w-1)/N$. The guarantee of choice (b) itself is reached with finitely many runs: as $V$ grows from $1$ to $w$, the options $o_j(V)$ change only at values of the form $p_{j,o}/\tau_j$, so the set
$$\mathcal V(w)=\{1\}\cup\Big\{\frac{p_{j,o}}{\tau_j}:\ j\in J,\ \tau_j>0,\ o\in O_j,\ 1<\frac{p_{j,o}}{\tau_j}\le w\Big\}$$
of at most $1+\sum_j|O_j|$ thresholds gives the same schedules as all $V\in[1,w]$, if ties between options of equal cost are broken by a fixed rule. The LP is solved only once. In the corollaries below, $\AVG$ uses the thresholds $\mathcal V(w)$, with the caps $\mu_t$ and the value $w$ that minimize the stated bound. The value $w$ need not be exact: since $\mathcal V(w)\subseteq\mathcal V(w')$ for $w\le w'$, a larger value $w'$ only adds schedules and keeps the guarantee. With choice (a), Theorem~\ref{thm:avg} is a guarantee for a single run; for two sequential types and $w=v$ it is $1+h_R(v)+v(1-1/M)$, as in Theorem~\ref{thm:dom}.

\subsection{Consequences}
For $x\ge1$ let $\omega(x)$ be the root $\omega\ge1$ of $\omega-\ln\omega=x$; in terms of the lower branch of the Lambert function, $\omega(x)=-W_{-1}(-e^{-x})$. For $A,B>0$,
\begin{equation}\label{eq:omega}
\min_{w>1}\frac{Aw+Bw\ln w}{w-1}=B\,\omega\Big(1+\frac AB\Big),
\end{equation}
because the derivative vanishes exactly when $w-\ln w=1+A/B$, and the value is then $Bw$.

\begin{coro}\label{cor:avgseq}
For two sequential types with $M\ge K$ and $R=M/K$, $\AVG$ is a $\bar\rho(M,K)$-approximation algorithm, where $\bar\rho(M,M)=3-1/M$ and, for $R>1$,
$$\bar\rho(M,K)=\min_{1<w\le R}\Big(1+h_R(w)+\Big(1-\frac1M\Big)\frac{w\ln w}{w-1}\Big).$$
We have $\bar\rho(M,K)<\rho(M,K)$ for $R>1$, and $\bar\rho(M,K)<1+\omega(2)<4.147$ on every platform.
\end{coro}
\begin{proof}
Here $a_t=1$, $\beta''=1-1/M$, $R_\mathrm A=1$ and $R_\mathrm B=R$. For $R>1$, use Theorem~\ref{thm:avg} with choice (b). For $R=1$ both multipliers are $1$ for every $w>1$. If $w$ is close enough to $1$, then $\mathcal V(w)=\{1\}$, so the schedule for $V=1$ satisfies $\Cmax\le\big(2+(1-1/M)w\ln w/(w-1)\big)\lambda^*$ for all these $w$; letting $w\to1$ gives the ratio $3-1/M$, with the single threshold $V=1$. For $R>1$, both terms of~\eqref{eq:rhoMK} have the form $1+h_R(v)+v(1-1/M)$ with $1<v\le R$, the first one with $v=R$, and $v\ln v/(v-1)<v$. Finally, let $w=\omega(2)$. The multiplier $h_R(w)$ is smaller than $w/(w-1)$, so by~\eqref{eq:omega} with $A=B=1$ the bound is below $1+\omega(2)$; values $w>R$ are not better than $w=R$, because $h_R(w)=1$ for $w\ge R$ and $w\ln w/(w-1)$ increases.
\end{proof}

As in~\eqref{eq:rhoMKsandwich}, $\bar\rho(R)-1/K\le\bar\rho(M,K)\le\bar\rho(R)$, where $\bar\rho(R)$ is the bound without the factor $1-1/M$: $\bar\rho(1)=3$ and $\bar\rho(R)=\min_{1<w\le R}\big(1+h_R(w)+w\ln w/(w-1)\big)$ for $R>1$. This function is shown in Figure~\ref{fig:rho}.

\begin{coro}\label{cor:avgq}
For $q\ge2$ sequential types, $\AVG$ is a $(1+\omega(q))$-approximation algorithm, and $1+\omega(q)<q+1+2\sqrt{q-1}$.
\end{coro}
\begin{proof}
A type with the most processors has multiplier $1$, the others at most $w/(w-1)$, and $\beta''<1$. By~\eqref{eq:omega} with $A=q-1$ and $B=1$, the ratio is at most $1+\omega(q)$. Since $2q-\ln(2q)\ge q$, we have $\omega(q)\le2q$, so $\omega(q)-q=\ln\omega(q)\le\ln(2q)<2\sqrt{q-1}$; the last inequality holds for $q=2$, and the right-hand side grows faster than the left-hand side.
\end{proof}

For $q=2,3,4$, the ratio $1+\omega(q)$ is $4.146$, $5.505$ and $6.749$, against $5$, $6.828$ and $8.464$ in~\cite{Fagnon24}. It is $q+\ln q+1+o(1)$, and by Section~\ref{sec:lp} no analysis relative to $\lambda^*$ gives less than $q+1$ for all numbers of processors.

\begin{coro}\label{cor:avgmold}
For moldable CPU tasks and sequential GPU tasks, with $Q=m-\mu+1$ and $a$, $\beta''$ and $\beta'$ as in Section~\ref{sec:mold}, $\AVG$ is a $\bar r(m,k)$-approximation algorithm, where
$$\bar r(m,k)=\min_{1\le\mu\le m}\ \min_{w>1}\Big(a\,h_{m\max\{1,k/Q\}}(w)+h_{\max\{1,Q/k\}}(w)+\beta''\,\frac{w\ln w}{w-1}\Big).$$
For all $m$ and $k$, $\bar r(m,k)\le\min_{\mu\le(m+1)/2}\beta'\,\omega\big(1+(a+1)/\beta'\big)$, and $\bar r(m,k)\le5.287$. Moreover,
$$\limsup_{m\to\infty}\ \sup_{k\ge1}\ \bar r(m,k)\le\omega(\varphi^2+1)<5.283 .$$
\end{coro}
\begin{proof}
The first claim is Theorem~\ref{thm:avg} with choice (b): $L_\mathrm C=m$, $L_\mathrm G=1$, $Q_\mathrm C=Q$ and $Q_\mathrm G=k$. The minimum over $w$ exists: if $\beta''>0$, then $m\max\{1,k/Q\}>1$, and the expression tends to $+\infty$ as $w\to1$ and as $w\to\infty$; if $\beta''=0$, then $k=Q=1$, and the expression is $m\,h_m(w)+1$, which is smallest, $m+1$, for every $w\ge m$ with $w>1$. The second claim uses $h_R(w)\le w/(w-1)$, $\beta''\le\beta'$ and~\eqref{eq:omega}. By~\eqref{eq:omega}, $\beta'\omega(1+(a+1)/\beta')$ increases with $a$ and with $\beta'$. For $\mu=\lceil\nu m\rceil$, the proof of Corollary~\ref{cor:mold} gives $a<\varphi$ and $\beta'\le1+1/((\sqrt5-2)m)$. This implies the limit, since $\varphi+1=\varphi^2$, and the value $5.287$ for $m>2000$. For $m\le2000$, we computed for every $m$ a bound that holds for all $k$, with $\beta'$ in place of $\beta''$. If $k\le Q$, the two multipliers are at most $h_m(w)$ and $h_Q(w)$, because $h_R(w)$ is non-decreasing in $R$; if $k\ge Q$, they are at most $w/(w-1)$ and $1$. Minimizing the larger of the two resulting bounds over $\mu$ and a grid of values $w$ gives at most $5.215$ for every $m\le2000$. The program is available with the code of the experiments.
\end{proof}

Table~\ref{tab:avg} compares the guarantees. On the listed platforms with $R\ge4$, averaging improves the bound of~\cite{Fagnon24} by $1.0$ to $1.2$; it improves that of Theorem~\ref{thm:mold} by about $2$ on typical nodes. The second gain has two sources: the average over the thresholds, and the multipliers $h_{R_t}$, which depend on the platform. When the number of cores per GPU grows, the multipliers of both types tend to $w/(w-1)$, and only the first one remains.

\begin{table}[t]
\caption{Guarantees of a single run, $\rho(M,K)$ (Theorem~\ref{thm:dom}) and $r(m,k)$ (Section~\ref{sec:mold}), and of $\AVG$, $\bar\rho(M,K)$ (Corollary~\ref{cor:avgseq}) and $\bar r(m,k)$ (Corollary~\ref{cor:avgmold}), with the best value of $w$. Values are rounded to three decimals.}
\label{tab:avg}
\centering
\small
\begin{tabular}{rrccc@{\qquad}rrccc}
\toprule
\multicolumn{5}{c}{two sequential types} & \multicolumn{5}{c}{moldable CPU tasks, sequential GPU tasks}\\
$M$ & $K$ & $\rho(M,K)$ & $\bar\rho(M,K)$ & $w$ & $m$ & $k$ & $r(m,k)$ & $\bar r(m,k)$ & $w$\\
\midrule
8 & 8 & 2.875 & 2.875 & 1 & 8 & 1 & 6.284 & 4.063 & 2.917\\
16 & 4 & 3.707 & 3.375 & 1.815 & 8 & 8 & 6.492 & 4.253 & 2.854\\
32 & 4 & 4.057 & 3.588 & 2.138 & 16 & 2 & 6.559 & 4.363 & 3.171\\
64 & 4 & 4.320 & 3.745 & 2.396 & 32 & 4 & 6.693 & 4.563 & 3.388\\
64 & 1 & 4.631 & 3.924 & 2.759 & 64 & 4 & 6.759 & 4.746 & 3.831\\
128 & 8 & 4.333 & 3.757 & 2.389 & 64 & 1 & 6.759 & 4.856 & 4.225\\
\multicolumn{2}{c}{$R\to\infty$} & 5 & 4.146 & 3.146 & 1024 & 1 & 6.849 & 5.184 & 4.990\\
\bottomrule
\end{tabular}
\end{table}

\subsection{A Limit for Rounding Followed by List Scheduling}
For an allocation $T$ of sequential tasks to two types, let $W_\mathrm A(T)/M+W_\mathrm B(T)/K$ be its load term and $\Lambda(T)$ the length of a longest chain for the times of $T$. The classical analysis bounds the makespan of $\LIST$ by the sum of these two quantities and compares this sum with $\lambda^*$. In such an analysis, the constant $1+\omega(2)$ cannot be improved by a better rounding alone, even one that treats all tasks jointly. The following instances do not even need precedence constraints, so that $\Lambda(T)$ is the longest processing time.

\begin{prop}\label{prop:twophase}
For every $\varepsilon>0$ there are $M\ge K$ and an instance with two sequential types and without precedence constraints such that every allocation $T$ satisfies
$$\frac{W_\mathrm A(T)}M+\frac{W_\mathrm B(T)}K+\Lambda(T)\ \ge\ \big(1+\omega(2)-\varepsilon\big)\lambda^* .$$
\end{prop}
\begin{proof}
Let $w=\omega(2)$, so that $w-1-\ln w=1$. For integers $I,n\ge1$ with $n\ge w-1$, let $\zeta_i=1+i(w-1)/I$ for $i=1,\dots,I$ and $b=(w-1)/(In)\le1$. The instance contains one task of length $1$ that can run only on A, $Mn$ tasks of length $1/n$ that can run only on A, and, for every $i$, a group of $Kn$ tasks with time $\zeta_i$ on A and time $b$ on B. If all tasks of a group run on B, they add $Kn\,b/K=(w-1)/I$ to its normalized load.

\emph{The LP.} Give the tasks of group $i$ the share $1/\zeta_i$ on A. Their LP times are $1+(1-1/\zeta_i)b\le1+b$, so no LP time exceeds $1+b$. The load of B is $\frac{w-1}I\sum_i(1-1/\zeta_i)$, a Riemann sum of $\int_1^w(1-1/\zeta)\,d\zeta=w-1-\ln w=1$; it tends to $1$ as $I\to\infty$. Every task of a group has work $\zeta_i\cdot(1/\zeta_i)=1$ on A in the LP, so the load of A is $1/M+1+IKn/M$. For any $\varepsilon'>0$, we choose $I$ and then $n$ large, and then $M/K$ large; this gives $\lambda^*\le1+\varepsilon'$.

\emph{Any allocation.} Let $v$ be the longest time under $T$ among the task of length $1$ and the tasks of the groups; then $1\le v\le w$ and $\Lambda(T)\ge v$. All tasks of the groups with $\zeta_i>v$ run on B. There are at least $I(w-v)/(w-1)$ such groups, so the load of B is at least $w-v$. The tasks of length $1/n$ add $1$ to the load of A, so
$$\frac{W_\mathrm A(T)}M+\frac{W_\mathrm B(T)}K+\Lambda(T)\ge1+(w-v)+v=1+w .$$
Dividing by $\lambda^*\le1+\varepsilon'$ proves the claim.
\end{proof}

The coefficients of~\eqref{eq:graham} do not change this limit: the longest task of the proof runs on A, where the coefficient is $1-1/M$, and $M$ can be arbitrarily large. Going below $1+\omega(2)$ for all platforms thus requires a better bound on the schedule, another scheduling algorithm or a better lower bound on $\OPT$ than $\lambda^*$, for instance from a stronger relaxation. The proposition is not a lower bound for the approximation ratio: in these instances, the loads of the two types and the longest task overlap in time, and by the proof every schedule has length at least $\max\{v,w-v\}\ge w/2>1.57$, while $\lambda^*$ is close to $1$.

\section{Experiments}\label{sec:exp}
We implemented the algorithms in Python~3.13 with NumPy~2.5 and solved the LPs with the HiGHS solver of SciPy~1.18. Running times are wall-clock times on a virtual machine with two cores of an Intel Xeon processor at $2.1$\,GHz. Since $\lambda^*\le\OPT$, the ratio $\Cmax/\lambda^*$ is an upper bound on the approximation ratio achieved on an instance. Section~\ref{sec:exp-random} uses random task graphs and Section~\ref{sec:exp-tile} the task graphs of two dense matrix factorizations; Section~\ref{sec:exp-groups} tests a rounding that splits groups of identical tasks, Section~\ref{sec:exp-sens} other models of the processing times, and Section~\ref{sec:exp-avg} averaging over time thresholds. Until then, every LP-based rule computes one schedule unless we say otherwise.

\paragraph{Methods.} For sequential tasks, we compare four LP-based rules, each followed by $\LIST$: HLP~\cite{Kedad15}, which rounds at the threshold $1/2$, FKLS20~\cite{Fagnon20}, FLR24~\cite{Fagnon24} and $\DOM$ (Theorem~\ref{thm:dom}). We also run the heuristic HEFT~\cite{Topcuoglu02} without insertion and HeteroPrio~\cite{Beaumont18}, a list scheduler used in task-based runtime systems. All list schedules after an LP-based rule use the bottom level of a task, computed with the chosen processing times, as priority. In HeteroPrio, an idle GPU takes the ready task with the largest acceleration factor and an idle CPU the ready task with the smallest one; we break ties by the bottom level computed with the smaller of the two processing times of every task. When no task is ready, an idle processor considers the tasks that run on the other type and that it would complete earlier, aborts one of them and restarts it from scratch (spoliation)~\cite{Beaumont18}. The original HeteroPrio aborts the task with the latest expected completion time~\cite{Beaumont18}; we abort the one of highest priority. The version analyzed by Eyraud-Dubois and Kumar~\cite{EyraudDubois20} also lets an idle processor spoliate when no ready task is favorable to its type; their bounds hold for every choice of the aborted task, and they found the task of highest priority often the best choice. The bounds of Table~\ref{tab:rho} are therefore not proven for our implementation, which we use as a strong practical reference.

\paragraph{Statistics.} We report the average and the worst value of $\Cmax/\lambda^*$ over the instances of a setting. For the $20$ random instances of a setting with sequential tasks, the half-width of the $95\%$ confidence interval of an average, computed with Student's $t$ distribution, is at most $0.043$ for $n=200$ and at most $0.064$ for all $n$; for the moldable algorithm it is at most $0.059$. We therefore do not interpret small differences between two methods in a single setting. Our conclusions rest on averages over many settings, whose confidence intervals are narrower (the half-width is at most $0.013$ for the averages over the $300$ random instances with sequential tasks), and on comparisons of the methods on the same instances. For the comparisons that we state, we give the numbers of instances on which each method is better and the $p$-value of a two-sided Wilcoxon signed-rank test on the paired ratios, leaving out the instances with equal ratios. With a Bonferroni correction for the $22$ tests, a $p$-value below $0.0023$ is significant at the level $0.05$.

\subsection{Random Task Graphs}\label{sec:exp-random}
\paragraph{Instances.} Task graphs are random layered DAGs: layers have about $\sqrt n$ tasks, and every task has one to three predecessors chosen at random in the two previous layers. The sequential CPU time of a task is uniform in $[1,100]$. Its GPU time is the CPU time divided by an acceleration factor drawn from a mixture: with probability $0.5$ log-uniform in $[2,30]$ (GPU-friendly tasks), with probability $0.3$ uniform in $[0.5,2]$, and with probability $0.2$ uniform in $[0.05,0.5]$ (CPU-friendly tasks). For moldable tasks, half of the tasks follow Amdahl's law with a sequential fraction uniform in $[0,0.3]$, and the other half the power law $p_j(l)=p_j(1)/l^d$ with $d$ uniform in $[0.5,1]$; both satisfy \Aone\ and \Atwo. Each setting uses $20$ instances for sequential tasks and $15$ for moldable tasks.

\paragraph{Sequential tasks.} Table~\ref{tab:exp-seq} shows the results for $n=200$. Over the $15$ settings with $n\in\{50,100,200\}$, the average ratios are $1.084$ for HLP, $1.071$ for FKLS20, $1.087$ for FLR24, $1.062$ for $\DOM$, $1.035$ for HEFT and $1.047$ for HeteroPrio. Among the LP-based rules, $\DOM$ is best or tied (at three decimals) in $8$ settings, FLR24 in $6$, FKLS20 in $5$ and HLP in $1$. When both types are admissible, $\DOM$ follows the LP, so it departs from HLP only when the choice of HLP is not a certificate. FLR24 is clearly better on the platform with a single GPU: it always chooses the eligible type with the smaller normalized load, which is the right tendency when one type has a single processor. Breaking the ties of $\DOM$ with this criterion keeps its guarantee, and we tested this variant, $\DOML$, which is the algorithm of~\cite{Fagnon24} with $v$ as its parameter: over the $60$ instances of each platform, it lowers the average ratio on $(64,1)$ from $1.221$ to $1.152$, but it raises it on $(32,4)$ from $1.032$ to $1.053$ and on $(64,4)$ from $1.018$ to $1.067$, so that its average over the $300$ instances is $1.062$, as for $\DOM$; on the tile graphs of Section~\ref{sec:exp-tile}, $\DOML$ is worse, $1.359$ against $1.284$. We therefore keep the tie-break by the LP. HEFT has the best average of these methods on random graphs but no worst-case guarantee~\cite{Amaris19}. HeteroPrio comes second, and it is better than $\DOM$ in $9$ of the $15$ settings. The methods complement each other: the shorter of the schedules of $\DOM$ and HEFT keeps the guarantee of $\DOM$ and has the average ratio $1.027$.

\begin{table}[t]
\caption{Sequential tasks, $n=200$: average / worst $\Cmax/\lambda^*$ over $20$ instances; the half-width of the $95\%$ confidence interval of every average is at most $0.043$. The last row gives the range of the proven guarantees on these platforms. $^\dagger$For HeteroPrio, the upper bound $2+R$ is proven for the version of~\cite{EyraudDubois20}, not for our implementation (Section~\ref{sec:exp}). $^\ddagger$For $\DOM$, the guarantee is $\rho(M,K)$ of Theorem~\ref{thm:dom} (Table~\ref{tab:rhoMK}); the bounds $\rho(R)$ range from $3.00$ to $4.66$, and the other guarantees in this row are stated as functions of $R$ and may also improve with Lemma~\ref{lem:list}.}
\label{tab:exp-seq}
\centering
\small
\setlength{\tabcolsep}{4pt}
\begin{tabular}{cccccccc}
\toprule
$(m,k)$ & $R$ & HLP & FKLS20 & FLR24 & $\DOM$ & HEFT & HeteroPrio\\
\midrule
(8,8) & 1 & 1.050 / 1.16 & 1.005 / 1.02 & 1.003 / 1.02 & 1.005 / 1.02 & 1.062 / 1.19 & 1.008 / 1.05\\
(16,4) & 4 & 1.071 / 1.23 & 1.048 / 1.16 & 1.092 / 1.18 & 1.048 / 1.16 & 1.016 / 1.08 & 1.023 / 1.07\\
(32,4) & 8 & 1.070 / 1.23 & 1.061 / 1.19 & 1.088 / 1.21 & 1.043 / 1.10 & 1.017 / 1.09 & 1.025 / 1.05\\
(64,4) & 16 & 1.046 / 1.13 & 1.041 / 1.13 & 1.109 / 1.27 & 1.042 / 1.13 & 1.010 / 1.08 & 1.031 / 1.12\\
(64,1) & 64 & 1.246 / 1.38 & 1.269 / 1.39 & 1.158 / 1.29 & 1.234 / 1.37 & 1.117 / 1.30 & 1.199 / 1.39\\
\midrule
guarantee & & 6 & 3.00--5.82 & 3.00--4.97 & 2.88--4.63$^\ddagger$ & none & 3--66$^\dagger$\\
\bottomrule
\end{tabular}
\end{table}

\paragraph{Moldable CPU tasks.} We compare $\HMLS$ (Theorem~\ref{thm:mold}, with the best cap $\mu=7,13,25$ for $m=16,32,64$; guarantee $r(m,k)=6.559$, $6.693$ and $6.759$ on the platforms $(16,2)$, $(32,4)$ and $(64,4)$, and $r(m)=6.825$ for all numbers of GPUs; our implementation computes $\alpha$ and $\beta$ with $\beta'$ instead of $\beta''$, for which the bound $(\alpha(a+1)+\beta\beta'')$ of Theorem~\ref{thm:mold} is $6.564$, $6.694$ and $6.760$) with three alternatives: every CPU task uses one core and the types are chosen by $\DOM$ (``sequential CPU''); a hybrid version of the CPA heuristic~\cite{Radulescu01}, which starts from the faster single-processor option of every task and adds cores to CPU tasks on the critical path while it exceeds the average load (``CPA-H''); and a moldable HEFT that gives every task, in the order of upward rank, the option with the earliest finish time (``M-HEFT''). Table~\ref{tab:exp-mold} shows the results. $\HMLS$ is the best in all settings, with average ratios between $1.30$ and $1.37$. Ignoring the parallelism of CPU tasks gives average ratios between $2.4$ and $5.3$, and the loss grows with the number of cores. CPA-H starts from the fastest single-processor options and overloads the few GPUs. M-HEFT gives every CPU task all $m$ cores in all our instances: when a task takes all cores, they become free at the same time, and the next CPU task again finishes earliest on all of them. The CPU tasks thus run one after the other, at a low efficiency when their speedup is far from linear. The LP sees both the global loads and the critical path.

\begin{table}[t]
\caption{Moldable CPU tasks and sequential GPU tasks: average / worst $\Cmax/\lambda^*$ over $15$ instances.}
\label{tab:exp-mold}
\centering
\begin{tabular}{ccccccc}
\toprule
$n$ & $(m,k)$ & $\HMLS$ & sequential CPU & CPA-H & M-HEFT\\
\midrule
50 & (16,2) & 1.37 / 1.57 & 3.24 / 5.08 & 2.81 / 3.65 & 1.86 / 2.10\\
50 & (32,4) & 1.30 / 1.42 & 4.28 / 5.18 & 3.02 / 4.43 & 2.08 / 2.32\\
50 & (64,4) & 1.31 / 1.46 & 5.33 / 8.37 & 3.41 / 4.96 & 2.36 / 2.88\\
100 & (16,2) & 1.33 / 1.50 & 2.43 / 2.95 & 2.90 / 3.53 & 2.05 / 2.21\\
100 & (32,4) & 1.33 / 1.48 & 3.77 / 4.48 & 2.53 / 3.26 & 2.39 / 2.59\\
100 & (64,4) & 1.32 / 1.43 & 4.51 / 5.78 & 3.46 / 4.36 & 2.89 / 3.26\\
\bottomrule
\end{tabular}
\end{table}

The gap between the guarantees and the measured ratios is expected: the guarantees are driven by adversarial tasks, which random instances rarely contain.

\paragraph{Running times.} Table~\ref{tab:time} gives running times. The LP dominates the cost of the LP-based algorithms: for $n=200$ it takes $11.6$\,ms on average, and the rounding with $\LIST$ $1.2$\,ms, against $0.9$\,ms for HEFT and $26.3$\,ms for HeteroPrio, whose spoliations restart tasks. On the largest tile graph of Section~\ref{sec:exp-tile}, LU with $N=20$ and $2870$ tasks, the LP takes $3.3$\,s, and $\DOM$ with $\LIST$ $0.12$\,s, against $0.03$\,s for HEFT and $0.11$\,s for HeteroPrio. For moldable tasks, the configuration LP has $n(m+1)+O(n)$ variables; for $n=100$ and $m=64$ it takes $108$\,ms on average, and the rounding with $\LIST$ $1.4$\,ms. On large graphs the LP takes seconds with our implementation. This is acceptable when the schedule is computed before the execution, or reused by an application that runs the same task graph many times, but not for decisions at run time, where list schedulers such as HeteroPrio remain the practical choice.

\begin{table}[t]
\caption{Running times in milliseconds. Random graphs: averages over the $100$ instances of each size $n$ (all platforms). Tile graphs: one run on the platform $(64,4)$. The LP times include building the model. The times of the rules do not include the LP; those of $\DOMGs$ include finding the classes and the slacks and the five list schedules. $\DOMGs$ (Section~\ref{sec:exp-groups}) coincides with $\DOM$ on random graphs.}
\label{tab:time}
\centering
\begin{tabular}{lrrrrrr}
\toprule
Graph & $n$ & LP & $\DOM$+$\LIST$ & $\DOMGs$ & HEFT & HeteroPrio\\
\midrule
Random & 50 & 4.0 & 0.30 & -- & 0.24 & 6.2\\
 & 100 & 6.3 & 0.59 & -- & 0.48 & 12.5\\
 & 200 & 11.6 & 1.24 & -- & 0.94 & 26.3\\
\midrule
Cholesky, $N=12$ & 364 & 45 & 3 & 14 & 1 & 76\\
Cholesky, $N=16$ & 816 & 232 & 9 & 34 & 3 & 138\\
Cholesky, $N=20$ & 1540 & 926 & 21 & 78 & 6 & 172\\
LU, $N=12$ & 650 & 167 & 6 & 36 & 3 & 98\\
LU, $N=16$ & 1496 & 781 & 32 & 123 & 5 & 117\\
LU, $N=20$ & 2870 & 3320 & 123 & 713 & 30 & 114\\
\bottomrule
\end{tabular}
\end{table}

\subsection{Tile Cholesky and LU Factorizations}\label{sec:exp-tile}
\paragraph{Instances.} Dense matrix factorizations are typical workloads of task-based runtime systems on CPU/GPU nodes~\cite{Augonnet11,Bosilca13,Beaumont18}. For a matrix of $N\times N$ tiles, we generate the task graph of the right-looking tile Cholesky factorization, with kernels POTRF, TRSM, SYRK and GEMM and $N+N(N-1)+N(N-1)(N-2)/6$ tasks, and the task graph of the tile LU factorization without pivoting, with kernels GETRF, TRSM and GEMM and $N+N(N-1)+(N-1)N(2N-1)/6$ tasks. The edges come from the data dependencies on tiles: a task depends on the last task that wrote a tile it accesses and, if it writes a tile, on the tasks that read this tile since its last write. The CPU time of a task is proportional to the number of floating-point operations of its kernel: $1$, $3$, $3$ and $6$ units for POTRF, TRSM, SYRK and GEMM, and $2$ units for GETRF, where one unit is $b^3/3$ operations for tiles of size $b\times b$. Its GPU time is its CPU time divided by the acceleration factor of the kernel measured by Beaumont, Eyraud-Dubois and Kumar~\cite{Beaumont18} with the Chameleon library on top of StarPU, tiles of size $960$, Intel Xeon E5-2680 (Haswell) cores and Nvidia K40-M GPUs: $1.72$ for POTRF, $8.72$ for TRSM, $26.96$ for SYRK and $28.80$ for GEMM. We found no published factor for GETRF and use that of POTRF, the other panel factorization; we vary this choice below. We take $N\in\{4,6,\dots,20\}$, that is, $20$ to $1540$ tasks for Cholesky and $30$ to $2870$ tasks for LU, and the five platforms of Table~\ref{tab:exp-seq}, which gives $90$ instances.

\paragraph{Sequential tasks.} Table~\ref{tab:exp-tile} gives the average and the worst ratio over the nine sizes for each factorization and platform. Over the $90$ instances, the average ratios are $1.389$ for HLP, $1.301$ for FKLS20, $1.416$ for FLR24, $1.284$ for $\DOM$, $1.348$ for HEFT and $1.274$ for HeteroPrio. $\DOM$ has the smallest average among the LP-based rules, and it is best or tied among them on $59$ instances, against $49$ for FKLS20, $37$ for HLP and $25$ for FLR24. On the smaller graphs, $N\le10$, it has the smallest average of all these methods, $1.158$, against $1.193$ for HeteroPrio and $1.264$ for HEFT; with as many GPUs as CPUs, it is also clearly better than HeteroPrio on Cholesky ($1.095$ against $1.230$ over all sizes). On the larger graphs, $N\ge12$, HeteroPrio is best, with average $1.339$ against $1.384$ for $\DOM$ and $1.415$ for HEFT, and its advantage grows with the number of CPUs, most clearly for LU. With a single GPU, all methods average between $1.47$ and $1.60$. Setting the factor of GETRF to $1$ or to $4$ changes the average ratios on LU by at most $0.04$ for $\DOM$ and for HeteroPrio; in both cases, $\DOM$ keeps the smallest average among the LP-based rules and HeteroPrio the smallest average for $N\ge12$.

\begin{table}[t]
\caption{Tile Cholesky and LU factorizations, sequential tasks: average / worst $\Cmax/\lambda^*$ over the nine sizes $N\in\{4,6,\dots,20\}$. The best average of each row is in bold. The guarantees are those of Table~\ref{tab:exp-seq}.}
\label{tab:exp-tile}
\centering
\small
\setlength{\tabcolsep}{4pt}
\begin{tabular}{llcccccc}
\toprule
Graph & $(m,k)$ & HLP & FKLS20 & FLR24 & $\DOM$ & HEFT & HeteroPrio\\
\midrule
Cholesky & (8,8) & 1.108 / 1.40 & \textbf{1.095} / 1.29 & 1.096 / 1.21 & \textbf{1.095} / 1.29 & 1.234 / 1.50 & 1.230 / 1.47\\
 & (16,4) & 1.269 / 1.59 & 1.230 / 1.42 & 1.390 / 1.45 & 1.184 / 1.38 & 1.316 / 1.55 & \textbf{1.176} / 1.32\\
 & (32,4) & 1.393 / 1.76 & 1.260 / 1.52 & 1.465 / 1.52 & 1.244 / 1.47 & 1.368 / 1.57 & \textbf{1.222} / 1.38\\
 & (64,4) & 1.516 / 1.97 & 1.387 / 1.62 & 1.490 / 1.67 & 1.301 / 1.63 & 1.433 / 1.62 & \textbf{1.278} / 1.48\\
 & (64,1) & 1.535 / 1.78 & \textbf{1.523} / 1.77 & 1.551 / 1.78 & 1.529 / 1.77 & 1.602 / 1.77 & 1.550 / 1.69\\
\midrule
LU & (8,8) & 1.296 / 1.88 & 1.134 / 1.31 & \textbf{1.113} / 1.23 & 1.134 / 1.31 & 1.157 / 1.32 & 1.158 / 1.37\\
 & (16,4) & 1.290 / 1.52 & 1.203 / 1.38 & 1.451 / 1.53 & 1.202 / 1.39 & 1.234 / 1.41 & \textbf{1.178} / 1.31\\
 & (32,4) & 1.434 / 1.97 & 1.254 / 1.44 & 1.549 / 1.61 & 1.258 / 1.39 & 1.289 / 1.50 & \textbf{1.212} / 1.40\\
 & (64,4) & 1.584 / 2.12 & 1.426 / 1.70 & 1.548 / 1.61 & 1.398 / 1.61 & 1.374 / 1.58 & \textbf{1.263} / 1.48\\
 & (64,1) & 1.469 / 1.65 & 1.502 / 1.85 & 1.507 / 1.64 & 1.490 / 1.85 & \textbf{1.468} / 1.74 & 1.475 / 1.72\\
\bottomrule
\end{tabular}
\end{table}

\paragraph{Why per-task rounding loses on large graphs.} The LP-based rules fall behind on large graphs with many CPUs because they round every task separately. For $N=20$ on the platform $(64,4)$, the LP solution loads both types to $\lambda^*$, but about half of the tasks are fractional ($53\%$ for Cholesky and $47\%$ for LU), and most of them are GEMM tasks ($705$ of $814$ for Cholesky and $1324$ of $1336$ for LU), which all have the same processing times. On Cholesky, $625$ of the $705$ fractional GEMM tasks have a CPU share between $0.50$ and $0.52$, and a per-task rule sends all of them to the same type. HLP, with threshold $1/2$, puts them on the CPUs, whose load becomes $1.55\lambda^*$; $\DOM$, FKLS20 and FLR24 put them on the GPUs, whose load becomes $1.41\lambda^*$ to $1.49\lambda^*$. On LU, the overloaded type has load $1.39\lambda^*$ with HLP and $1.22\lambda^*$ to $1.45\lambda^*$ with the other rules. With HeteroPrio, which chooses the type of a task when the task becomes ready, the larger of the two loads is only $1.34\lambda^*$ on Cholesky and $1.17\lambda^*$ on LU. Splitting a group of identical fractional tasks between the two types in the proportions of the LP avoids this, but the GEMM tasks sent to the CPUs then violate both conditions of $\DOM$ for $R=16$: their normalized load on the CPUs is $1.8$ times that on the GPUs, which exceeds $u\approx1.61$, so the load condition holds on the CPUs only for $x_j=1$, and the time condition requires $x_j\ge0.56$. So Theorem~\ref{thm:dom} does not cover them. Section~\ref{sec:exp-groups} tests such a rounding.

\paragraph{Moldable CPU tasks.} Tile kernels can also run on several cores. We assume Amdahl's law with a sequential fraction of $0.3$ for POTRF and GETRF and $0.05$ for TRSM, SYRK and GEMM; these values are illustrative, not measured, and Section~\ref{sec:exp-sens} varies them. The GPU times are as above, $N\in\{4,6,\dots,12\}$ (at most $650$ tasks), and the platforms are those of Table~\ref{tab:exp-mold}. Table~\ref{tab:exp-tile-mold} shows the results. Over the $30$ instances, the average ratio is $1.321$ for $\HMLS$, $1.329$ for M-HEFT, $1.720$ for the sequential CPU variant and $1.858$ for CPA-H. M-HEFT is better on the smallest graphs ($N\le6$: $1.140$ against $1.235$ for $\HMLS$), and $\HMLS$ is better on the larger ones ($N\ge8$: $1.378$ against $1.455$, and better on $15$ of the $18$ instances). The worst ratio of $\HMLS$ is $1.60$, and its LP takes at most $2.0$ seconds.

\begin{table}[t]
\caption{Tile Cholesky and LU factorizations, moldable CPU tasks (Amdahl's law, see the text) and sequential GPU tasks: average / worst $\Cmax/\lambda^*$ over the five sizes $N\in\{4,6,\dots,12\}$. The best average of each row is in bold.}
\label{tab:exp-tile-mold}
\centering
\begin{tabular}{llcccc}
\toprule
Graph & $(m,k)$ & $\HMLS$ & sequential CPU & CPA-H & M-HEFT\\
\midrule
Cholesky & (16,2) & 1.32 / 1.40 & 1.60 / 1.76 & 1.79 / 2.04 & \textbf{1.26} / 1.43\\
 & (32,4) & 1.30 / 1.40 & 1.67 / 1.86 & 1.71 / 1.90 & \textbf{1.27} / 1.49\\
 & (64,4) & \textbf{1.30} / 1.51 & 1.87 / 2.13 & 1.92 / 2.19 & 1.33 / 1.59\\
\midrule
LU & (16,2) & \textbf{1.31} / 1.34 & 1.59 / 1.90 & 1.93 / 2.16 & 1.32 / 1.45\\
 & (32,4) & \textbf{1.30} / 1.49 & 1.68 / 1.91 & 1.79 / 1.96 & 1.32 / 1.51\\
 & (64,4) & \textbf{1.38} / 1.60 & 1.91 / 2.10 & 2.01 / 2.31 & 1.47 / 1.73\\
\bottomrule
\end{tabular}
\end{table}

\subsection{Splitting Groups of Identical Tasks}\label{sec:exp-groups}
\paragraph{Rules.} We call two tasks identical if they have the same processing times on both types; in the tile graphs, the tasks of a kernel are identical. Rule $\DOMG$ starts from $\DOM$ and changes the types in every class $g$ of at least two identical tasks: it puts $c_g=\lfloor\sum_{j\in g}x_j+1/2\rfloor$ tasks of $g$ on the CPUs and the others on the GPUs, so that the loads of the class on both types are within one task of its LP loads. The CPUs receive the tasks with the largest $x_j$. Ties are frequent, because many identical tasks have the same $x_j$; they are broken by the slack of a task in the LP, the length of a longest path with the LP times $\tau$ minus the length of a longest path through the task, and the task with more slack goes to the type on which the class is slower. Rule $\DOMG$ has no guarantee, because a task sent to its slower type may take much longer than its LP time $\tau_j$. Rule $\DOMGs$ moves only part of the way: for $\theta\in\{0,1/4,1/2,3/4,1\}$, every class $g$ gets $c_g(\theta)=\mathrm{round}\big(c_g^{\DOM}+\theta(c_g-c_g^{\DOM})\big)$ tasks on the CPUs, where $c_g^{\DOM}$ is its number of CPU tasks under $\DOM$, and the tasks that change type are taken in the order above (Algorithm~\ref{alg:domg}). $\DOMGs$ schedules the five allocations with $\LIST$ and keeps the shortest schedule. For $\theta=0$ the allocation is that of $\DOM$, so $\DOMGs$ keeps the guarantee of $\DOM$ (Theorem~\ref{thm:dom}); it costs five list schedules instead of one (Table~\ref{tab:time}). No two tasks of our random graphs are identical, so the two rules coincide with $\DOM$ there.

\begin{algorithm}[t]
\caption{$\DOMGs$ for two sequential types}
\label{alg:domg}
\begin{algorithmic}[1]
\REQUIRE task graph, times $a_j$ (CPU) and $b_j$ (GPU), $m$ CPUs, $k$ GPUs, a set $\Theta\ni0$ of values in $[0,1]$
\STATE solve \CLP; let $x_j$ be the CPU share and $\tau_j$ the LP time of task $j$
\STATE let $T^0$ be the allocation of $\DOM$, and $s_j$ the slack of task $j$ for the times $\tau$
\FORALL{classes $g$ of at least two identical tasks}
  \STATE $c_g\gets\lfloor\sum_{j\in g}x_j+1/2\rfloor$, and $c^0_g\gets$ the number of tasks of $g$ on the CPUs in $T^0$
  \STATE rank the tasks of $g$ by non-increasing $x_j$ (rounded to six decimals), then by non-increasing $s_j$ if $g$ is slower on the CPUs and by non-decreasing $s_j$ otherwise, then by index
\ENDFOR
\FORALL{$\theta\in\Theta$}
  \STATE $T\gets T^0$
  \FORALL{classes $g$ of at least two identical tasks}
    \STATE $c\gets\mathrm{round}\big(c^0_g+\theta(c_g-c^0_g)\big)$
    \STATE \textbf{if} $c>c^0_g$, move to the CPUs the $c-c^0_g$ best-ranked tasks of $g$ that are on the GPUs in $T$
    \STATE \textbf{if} $c<c^0_g$, move to the GPUs the $c^0_g-c$ worst-ranked tasks of $g$ that are on the CPUs in $T$
  \ENDFOR
  \STATE schedule $T$ with $\LIST$, with the bottom levels as priorities
\ENDFOR
\RETURN the shortest of the $|\Theta|$ schedules
\end{algorithmic}
\end{algorithm}

\paragraph{Results.} Table~\ref{tab:exp-groups} compares the rules on the $90$ tile instances. $\DOMG$ alone is worse than $\DOM$ ($1.390$ against $1.284$): it balances the loads, but it puts many tasks on their slower type, including tasks on long paths. The better of $\DOM$ and $\DOMG$ averages $1.265$. $\DOMGs$ averages $1.248$, the smallest average of the methods considered so far, against $1.274$ for HeteroPrio; it is better than HeteroPrio on $50$ of the $90$ instances and worse on $31$ ($p=0.022$, Table~\ref{tab:tests}). On the larger graphs, $N\ge12$, it averages $1.333$, against $1.339$ for HeteroPrio and $1.384$ for $\DOM$, and the difference from HeteroPrio is not significant ($p=0.98$). For $N\ge12$, it is better than HeteroPrio on average on four of the ten combinations of factorization and platform: those with as many GPUs as CPUs, LU with $(16,4)$ and Cholesky with one GPU. On the other six, it removes between $0\%$ (Cholesky with $(16,4)$, where it keeps $\DOM$) and $95\%$ (LU with $(64,1)$) of the gap between $\DOM$ and HeteroPrio; on LU with $(64,4)$, the hardest case, it removes $55\%$ and averages $1.458$ against $1.357$. The best $\theta$ is $0$, that is, $\DOM$ itself, on $42$ instances, and $1/4$, $1/2$, $3/4$ and $1$ on $17$, $15$, $10$ and $6$ instances: moving part of the way toward the proportions of the LP is usually better than the full split. With the factor of GETRF set to $1$, $\DOMGs$ is also better than HeteroPrio on LU on average ($1.212$ against $1.260$); with the factor $4$, it is not ($1.288$ against $1.268$).

\paragraph{Fairness, candidates and ties.} $\DOMGs$ keeps the best of five schedules, while HeteroPrio computes one. Eyraud-Dubois and Kumar~\cite{EyraudDubois20} compared three choices of the task to spoliate, namely the task of highest priority, the task with the latest expected completion time and the task most favorable to the idle processor, and kept the best schedule. The best of these three variants of HeteroPrio averages $1.268$ over the $90$ tile instances ($1.187$ for $N\le10$ and $1.332$ for $N\ge12$), against $1.248$ ($1.142$ and $1.333$) for $\DOMGs$; the difference is not significant ($p=0.061$ over all instances and $p=0.74$ for $N\ge12$). On the random graphs it averages $1.042$, against $1.047$ for our default variant. For $\DOMGs$, the grid of values of $\theta$ matters little beyond five values: with the grids $\{0,1\}$, $\{0,1/2,1\}$ and the grids of $5$, $9$ and $17$ equally spaced values, it averages $1.265$, $1.254$, $1.248$, $1.244$ and $1.242$, and its running time grows roughly in proportion to the number of values, from $0.23$\,s to $1.66$\,s for LU with $N=20$ on $(64,4)$. A single fixed $\theta$, which has no guarantee, does not help: $\theta=1/4$, $1/2$ and $1$ average $1.281$, $1.296$ and $1.390$. What makes the rule work is the choice among several values of $\theta$, made instance by instance. Breaking the ties of a class by task index instead of slack raises the average of $\DOMGs$ from $1.248$ to $1.259$, and from $1.333$ to $1.349$ for $N\ge12$.

\begin{table}[t]
\caption{Splitting groups of identical tasks on tile graphs, sequential tasks: average $\Cmax/\lambda^*$. Top: all $90$ instances, the $40$ instances with $N\le10$ and the $50$ with $N\ge12$. Bottom: $N\ge12$, for each factorization and platform ($5$ instances each). The best average of each row is in bold.}
\label{tab:exp-groups}
\centering
\small
\begin{tabular}{llccccc}
\toprule
Instances & & $\DOM$ & $\DOMG$ & better of the two & $\DOMGs$ & HeteroPrio\\
\midrule
all & & 1.284 & 1.390 & 1.265 & \textbf{1.248} & 1.274\\
$N\le10$ & & 1.158 & 1.264 & 1.155 & \textbf{1.142} & 1.193\\
$N\ge12$ & & 1.384 & 1.491 & 1.353 & \textbf{1.333} & 1.339\\
\midrule
Cholesky, $N\ge12$ & (8,8) & 1.171 & 1.456 & 1.171 & \textbf{1.165} & 1.343\\
 & (16,4) & 1.253 & 1.557 & 1.253 & 1.253 & \textbf{1.219}\\
 & (32,4) & 1.360 & 1.568 & 1.360 & 1.348 & \textbf{1.307}\\
 & (64,4) & 1.462 & 1.613 & 1.450 & 1.421 & \textbf{1.408}\\
 & (64,1) & 1.674 & 1.571 & 1.571 & \textbf{1.531} & 1.589\\
\midrule
LU, $N\ge12$ & (8,8) & 1.240 & 1.429 & 1.240 & \textbf{1.220} & 1.265\\
 & (16,4) & 1.230 & 1.289 & 1.228 & \textbf{1.205} & 1.209\\
 & (32,4) & 1.335 & 1.402 & 1.311 & 1.289 & \textbf{1.256}\\
 & (64,4) & 1.582 & 1.551 & 1.503 & 1.458 & \textbf{1.357}\\
 & (64,1) & 1.531 & 1.473 & 1.445 & 1.438 & \textbf{1.433}\\
\bottomrule
\end{tabular}
\end{table}

\subsection{Sensitivity to the Model of Processing Times}\label{sec:exp-sens}
\paragraph{CPU time of the kernels.} The CPU times of Section~\ref{sec:exp-tile} are proportional to the numbers of operations, as if every kernel ran at the speed of GEMM, but panel factorizations and triangular solves run at a lower speed on CPU cores. We therefore also divide the CPU time of every kernel by an efficiency relative to GEMM: $0.5$ for POTRF and GETRF and $0.8$ for TRSM and SYRK (``moderate''), or $0.25$ for POTRF and GETRF, $0.6$ for TRSM and $0.8$ for SYRK (``strong''). We keep the measured acceleration factors, so the GPU times are scaled in the same way. These efficiencies are illustrative, not measured. Table~\ref{tab:exp-sens} shows the results. Slower panel kernels make the critical path longer compared with the total work, and the averages of all methods except FLR24 decrease. Over all instances, $\DOM$ has the smallest average among the per-task LP-based rules with the moderate model and is within $0.001$ of FKLS20 with the strong one; on the smaller graphs, FKLS20 is better with these two models. The advantage of HeteroPrio on large graphs shrinks with the moderate model and is reversed with the strong one ($N\ge12$: $1.262$ for $\DOM$ against $1.278$). $\DOMGs$ has the smallest average, or is tied for it, in every row.

\begin{table}[t]
\caption{Paired comparisons on the same instances. ``A better'' and ``B better'' count the instances on which the ratio $\Cmax/\lambda^*$ of A or of B is smaller by more than $10^{-9}$; $p$ is the two-sided Wilcoxon signed-rank test on the pairs with different ratios. The last block concerns Section~\ref{sec:exp-avg}. HP best of 3: the best of three variants of HeteroPrio (Section~\ref{sec:exp-groups}); fr.: fractions. With a Bonferroni correction for the $22$ tests, $p<0.0023$ is significant at the level $0.05$.}
\label{tab:tests}
\centering
\small
\setlength{\tabcolsep}{4pt}
\begin{tabular}{llrrrrl}
\toprule
Instances & A vs B & $n$ & A better & B better & tied & $p$\\
\midrule
Random, sequential & $\DOM$ vs FKLS20 & 300 & 48 & 21 & 231 & $2\cdot10^{-5}$\\
 & $\DOM$ vs FLR24 & 300 & 161 & 85 & 54 & $6\cdot10^{-8}$\\
 & $\DOM$ vs HLP & 300 & 81 & 18 & 201 & $4\cdot10^{-13}$\\
 & HEFT vs $\DOM$ & 300 & 170 & 32 & 98 & $1\cdot10^{-15}$\\
 & HeteroPrio vs $\DOM$ & 300 & 141 & 78 & 81 & $2\cdot10^{-7}$\\
\midrule
Tile, sequential & $\DOM$ vs FKLS20 & 90 & 31 & 16 & 43 & $9\cdot10^{-4}$\\
 & $\DOMGs$ vs $\DOM$ & 90 & 48 & 0 & 42 & $7\cdot10^{-15}$\\
 & $\DOMGs$ vs HeteroPrio & 90 & 50 & 31 & 9 & $0.022$\\
 & $\DOMGs$ vs HP best of 3 & 90 & 50 & 31 & 9 & $0.061$\\
Tile, seq., $N\ge12$ & HeteroPrio vs $\DOM$ & 50 & 34 & 16 & 0 & $0.010$\\
 & $\DOMGs$ vs HeteroPrio & 50 & 24 & 26 & 0 & $0.98$\\
 & $\DOMGs$ vs HP best of 3 & 50 & 24 & 26 & 0 & $0.74$\\
\midrule
Random, moldable & $\HMLS$ vs M-HEFT & 90 & 90 & 0 & 0 & $2\cdot10^{-16}$\\
Tile, mold., default, $N\ge8$ & $\HMLS$ vs M-HEFT & 18 & 15 & 3 & 0 & $0.002$\\
Tile, mold., smaller fractions & $\HMLS$ vs M-HEFT & 30 & 3 & 27 & 0 & $3\cdot10^{-7}$\\
Tile, mold., larger fr., $N\ge8$ & $\HMLS$ vs M-HEFT & 18 & 17 & 1 & 0 & $2\cdot10^{-5}$\\
\midrule
Random, sequential & $\AVG_5$ vs $\DOM$ & 300 & 169 & 31 & 100 & $1\cdot10^{-26}$\\
 & $\AVG_5$ vs HeteroPrio & 300 & 162 & 43 & 95 & $2\cdot10^{-17}$\\
 & $\AVG_5$ vs HEFT & 300 & 70 & 99 & 131 & $0.46$\\
Tile, sequential & $\AVG_5$+G vs $\DOMGs$ & 90 & 11 & 0 & 79 & $0.001$\\
 & $\AVG_5$+G vs HeteroPrio & 90 & 53 & 28 & 9 & $0.006$\\
Random, moldable & $\AVG_5$ vs $\HMLS$ & 90 & 49 & 32 & 9 & $0.001$\\
\bottomrule
\end{tabular}
\end{table}

\begin{table}[t]
\caption{Tile graphs, sequential tasks, three models of the CPU time of a kernel (``flops'' is the model of Section~\ref{sec:exp-tile}; see the text for the others): average $\Cmax/\lambda^*$ over all $90$ instances, over the $40$ instances with $N\le10$ and over the $50$ with $N\ge12$. The best average of each row is in bold.}
\label{tab:exp-sens}
\centering
\small
\setlength{\tabcolsep}{4pt}
\begin{tabular}{llccccccc}
\toprule
Model & Sizes & HLP & FKLS20 & FLR24 & $\DOM$ & HEFT & HeteroPrio & $\DOMGs$\\
\midrule
flops & all & 1.389 & 1.301 & 1.416 & 1.284 & 1.348 & 1.274 & \textbf{1.248}\\
 & $N\le10$ & 1.202 & 1.177 & 1.380 & 1.158 & 1.264 & 1.193 & \textbf{1.142}\\
 & $N\ge12$ & 1.539 & 1.400 & 1.445 & 1.384 & 1.415 & 1.339 & \textbf{1.333}\\
\midrule
moderate & all & 1.299 & 1.257 & 1.433 & 1.243 & 1.327 & 1.245 & \textbf{1.203}\\
 & $N\le10$ & 1.099 & 1.080 & 1.432 & 1.095 & 1.177 & 1.111 & \textbf{1.085}\\
 & $N\ge12$ & 1.458 & 1.398 & 1.434 & 1.362 & 1.448 & 1.353 & \textbf{1.297}\\
\midrule
strong & all & 1.190 & 1.169 & 1.454 & 1.170 & 1.226 & 1.185 & \textbf{1.141}\\
 & $N\le10$ & 1.058 & \textbf{1.051} & 1.472 & 1.055 & 1.082 & 1.069 & \textbf{1.051}\\
 & $N\ge12$ & 1.296 & 1.263 & 1.439 & 1.262 & 1.342 & 1.278 & \textbf{1.213}\\
\bottomrule
\end{tabular}
\end{table}

\paragraph{Speedup of moldable kernels.} Section~\ref{sec:exp-tile} assumes Amdahl's law with sequential fractions $0.3$ for POTRF and GETRF and $0.05$ for the other kernels. With smaller fractions, $0.1$ and $0.01$, the speedups are nearly linear and M-HEFT is better than $\HMLS$: its average ratio over the $30$ instances is $1.287$ against $1.428$, and it is better on all $18$ instances with $N\ge8$. With larger fractions, $0.5$ and $0.1$, $\HMLS$ is better than M-HEFT on $17$ of the $18$ instances with $N\ge8$ ($1.294$ against $1.444$ on average) and has the smaller average over the $30$ instances ($1.219$ against $1.293$). With the smaller fractions, removing the cap of $\HMLS$, which loses the guarantee, does not help for $N\ge8$ ($1.382$ against $1.371$ with the cap), so the cap is not the reason for the difference. The allocations explain it. M-HEFT runs every CPU task on all $m$ cores (Section~\ref{sec:exp-random}). With nearly linear speedups, this costs little work and shortens the paths: for $N\ge8$, the CPU load of its allocation is $1.24\lambda^*$, against $0.70\lambda^*$ for $\HMLS$, but its critical path is $0.49\lambda^*$, against $1.01\lambda^*$. Scheduling the allocation of M-HEFT with $\LIST$ gives $1.254$ instead of $1.256$, so the difference comes from the allocation, not from the list scheduler. With the default and the larger fractions, running every CPU task on all cores costs more work (CPU loads $1.37\lambda^*$ and $1.26\lambda^*$ for $N\ge8$), and $\HMLS$ is better. With both new models, ignoring the parallelism of the CPU tasks is much worse (average $2.386$ and $1.361$), and the worst ratio of $\HMLS$ is at most $1.65$.

\subsection{Averaging over Time Thresholds}\label{sec:exp-avg}
\paragraph{Methods.} $\AVG_N$ is $\AVG$ with the $N$ thresholds of choice (c) in Section~\ref{sec:avg}. For sequential tasks, $w$ minimizes the guarantee for this $N$; for $N=5$ the guarantees on the five platforms range from $2.88$ to $4.09$, against $2.88$ to $4.63$ for $\DOM$. When $M=K$, $\AVG_N$ has the single threshold $1$. For moldable tasks, we choose $\mu$ and $w$ with the simpler multipliers $w/(w-1)$ for both types; by Theorem~\ref{thm:avg}, the guarantees for $N=5$ are $4.725$, $4.905$ and $5.071$ on the platforms $(16,2)$, $(32,4)$ and $(64,4)$, and only options with $y_{j,o}>0$ are used, which does not change the proof. Adding candidate schedules never weakens a guarantee, so we also test $\AVG_5$+$\DOM$, which adds the allocation of $\DOM$, and $\AVG_5$+G, which adds the five allocations of $\DOMGs$. The instances are those of the previous sections.

\begin{table}[t]
\caption{Averaging over time thresholds: $\Cmax/\lambda^*$ on the instances of Sections~\ref{sec:exp-random} and~\ref{sec:exp-tile}. Top: sequential tasks ($300$ random and $90$ tile instances; ``small'' is $N\le10$ and ``large'' $N\ge12$). Bottom: moldable tasks ($90$ and $30$ instances; ``small'' is $N\le6$ and ``large'' $N\ge8$). The best average of each column among the methods shown is in bold.}
\label{tab:exp-avg}
\centering
\small
\begin{tabular}{lrrrrrr}
\toprule
 & \multicolumn{2}{c}{random graphs} & \multicolumn{4}{c}{tile graphs}\\
Method & average & worst & average & small & large & worst\\
\midrule
$\DOM$ & 1.062 & 1.46 & 1.284 & 1.158 & 1.384 & 1.85\\
$\DOMGs$ & -- & -- & 1.248 & 1.142 & 1.333 & 1.67\\
HeteroPrio & 1.047 & 1.44 & 1.274 & 1.193 & 1.339 & 1.72\\
$\AVG_5$ & 1.029 & 1.38 & 1.314 & 1.160 & 1.438 & 1.78\\
$\AVG_9$ & \textbf{1.027} & 1.38 & 1.312 & 1.157 & 1.437 & 1.77\\
$\AVG_5$+$\DOM$ & \textbf{1.027} & 1.38 & 1.272 & 1.152 & 1.367 & 1.77\\
$\AVG_5$+G & -- & -- & \textbf{1.244} & \textbf{1.140} & \textbf{1.327} & 1.67\\
\midrule
$\HMLS$ & 1.326 & 1.57 & 1.321 & \textbf{1.235} & 1.378 & 1.60\\
$\AVG_5$ (moldable) & 1.302 & 1.58 & 1.315 & 1.238 & 1.367 & 1.52\\
$\AVG_9$ (moldable) & \textbf{1.292} & 1.53 & \textbf{1.314} & 1.238 & \textbf{1.365} & 1.52\\
\bottomrule
\end{tabular}
\end{table}

\paragraph{Results.} Table~\ref{tab:exp-avg} shows the results, and the last block of Table~\ref{tab:tests} the paired comparisons. On random graphs with sequential tasks, $\AVG_5$ averages $1.029$, against $1.062$ for $\DOM$ and $1.047$ for HeteroPrio, and both differences are significant. HEFT averages $1.035$; it is better than $\AVG_5$ on $99$ instances and worse on $70$, and the difference is not significant. The gain over $\DOM$ is largest with a single GPU ($1.123$ against $1.221$). On tile graphs, $\AVG_5$ alone is worse than $\DOM$ on the larger graphs ($1.438$ against $1.384$). Like FLR24, it takes the smaller normalized load among the available types and sends many identical GEMM tasks to one type, the problem described in Section~\ref{sec:exp-tile}. As a set of additional candidates it is useful: $\AVG_5$+G has the smallest average, $1.244$ against $1.248$ for $\DOMGs$, and the guarantee of $\AVG_5$ instead of that of $\DOM$. It is never worse than $\DOMGs$, by construction. Its advantage over HeteroPrio ($53$ instances against $28$, $p=0.006$) is not significant after the correction. For moldable tasks, $\AVG_5$ is better than $\HMLS$ on random graphs ($1.302$ against $1.326$) and equal to it on most tile instances.

These comparisons favor $\AVG$ in one respect: it keeps the best of $N$ schedules, while $\DOM$, $\HMLS$, HEFT and HeteroPrio compute one, and $\AVG_5$+G computes ten. Its rounding and list scheduling cost $N$ times as much, but the LP, which dominates the running time, is solved only once.

\FloatBarrier
\section{Concluding Remarks}\label{sec:conclusion}
For task graphs on two types of sequential processors, weighting the loads of the two types differently and controlling the time of every task gives the ratio $\rho(R)$, which improves on the best known bounds for every ratio $R>1$ of the numbers of processors and stays below $5$; with the extension of the lemma of Jansen and Ohnesorge~\cite{Jansen26} to several types, the guarantee on a given platform is the smaller $\rho(M,K)$. For moldable CPU tasks with sequential GPU tasks, a single run gives a ratio of at most $6.866$, and for many cores no analysis of a single run with a certificate for every task proves a ratio smaller than $\varphi^4$ by a constant for all numbers of GPUs. Averaging over several time thresholds goes below both bounds: the ratio is below $4.147$ for two sequential types and at most $5.287$ for moldable CPU tasks, and $1+\omega(q)$ for $q$ sequential types.

Several questions remain open. For two types, the gap between the conditional lower bound $3$ and $\bar\rho(R)$ is open for every $R>1$, where $\bar\rho(R)$ is the bound of Section~\ref{sec:avg} for many processors. For $M=K$ our guarantee $3-1/M$ is best possible relative to $\lambda^*$. By Proposition~\ref{prop:twophase}, going below $1+\omega(2)$ for all platforms requires a better bound on list schedules, in which loads and critical path overlap, another scheduling algorithm or a stronger relaxation. For moldable tasks, we do not know the best ratio that averaging can prove; Jansen and Ohnesorge~\cite{Jansen26} also vary the cap from run to run, and exploiting convex work, in particular for a single GPU, may give smaller bounds. Finally, the exact form of $\AVG$ may compute one schedule for every option of every task, and $N$ fixed thresholds increase the guarantee by up to $\beta''(w-1)/N$; a better choice of few thresholds would reduce the number of schedules.

The experiments raise two practical questions. First, splitting groups of identical tasks in the proportions of the LP makes LP rounding competitive with HeteroPrio on tile factorizations, but $\DOMGs$ keeps its guarantee only because it also tries $\DOM$, and $\AVG_5$+G only because it also tries the thresholds of $\AVG$. A guarantee for the split itself needs an argument that is not per task. Second, HeteroPrio, which chooses the type of a task when the task becomes ready, remains clearly better on large LU graphs with four GPUs ($1.357$ against $1.458$ for $\DOMGs$ on $(64,4)$ and $N\ge12$). An LP rounding fixes all types before the schedule is built; letting the list scheduler revise them at run time without losing the guarantee is a natural next step. Other objectives, such as the weighted sum of completion times, and communication delays between CPUs and GPUs (Section~\ref{sec:pre}) are natural extensions.

\section*{Data Availability}
The Python code of the algorithms, the instance generators, the scripts of all experiments, the programs that check Corollary~\ref{cor:mold} for $m\le931$ and Corollary~\ref{cor:avgmold} for $m\le2000$, and the raw results are available as ancillary files with the arXiv version of this paper, together with a script that reruns all experiments and compares every number with the original results. All instances use fixed random seeds, and the linear programs are solved with the HiGHS solver of SciPy. When a linear program has several optimal solutions, different platforms or versions of the solver may return different ones; the value $\lambda^*$ is the same, but the rounding may differ. Rerunning all experiments on a second computer (Windows, SciPy~1.18.1) reproduced every number exactly except on one random instance with sequential tasks ($n=200$, platform $(64,1)$), where $\lambda^*$ was identical but the LP returned another optimal solution; this changes one average in Table~\ref{tab:exp-seq} by $0.001$ and no other number reported in the paper.

\section*{Acknowledgment}
The author used Claude (Anthropic), a large language model, as an assistant in this work: to expand and check the proofs, to write the numerical verification programs and the experiments, to survey recent literature, and to draft and edit the manuscript. The author reviewed and edited all AI-assisted content and takes full responsibility for the content of this paper.


\begin{thebibliography}{10}
\providecommand{\url}[1]{#1}
\csname url@rmstyle\endcsname
\providecommand{\newblock}{\relax}
\providecommand{\bibinfo}[2]{#2}
\providecommand\BIBentrySTDinterwordspacing{\spaceskip=0pt\relax}
\providecommand\BIBentryALTinterwordstretchfactor{4}
\providecommand\BIBentryALTinterwordspacing{\spaceskip=\fontdimen2\font plus
\BIBentryALTinterwordstretchfactor\fontdimen3\font minus
  \fontdimen4\font\relax}
\providecommand\BIBforeignlanguage[2]{{%
\expandafter\ifx\csname l@#1\endcsname\relax
\typeout{** WARNING: IEEEtran.bst: No hyphenation pattern has been}%
\typeout{** loaded for the language `#1'. Using the pattern for}%
\typeout{** the default language instead.}%
\else
\language=\csname l@#1\endcsname
\fi
#2}}

\bibitem{Amaris19}
M.~Amaris, G.~Lucarelli, C.~Mommessin, and D.~Trystram, ``Generic algorithms
  for scheduling applications on heterogeneous platforms,'' \emph{Concurrency
  and Computation: Practice and Experience}, vol.~31, no.~15, p. e4647, 2019.

\bibitem{Augonnet11}
C.~Augonnet, S.~Thibault, R.~Namyst, and P.-A. Wacrenier, ``{StarPU}: a unified
  platform for task scheduling on heterogeneous multicore architectures,''
  \emph{Concurrency and Computation: Practice and Experience}, vol.~23, no.~2,
  pp. 187--198, 2011.

\bibitem{Bansal09}
N.~Bansal and S.~Khot, ``Optimal long code test with one free bit,'' in
  \emph{Proceedings of the 50th Annual IEEE Symposium on Foundations of
  Computer Science (FOCS)}.\hskip 1em plus 0.5em minus 0.4em\relax IEEE, 2009,
  pp. 453--462.

\bibitem{Bazzi15}
A.~Bazzi and A.~Norouzi-Fard, ``Towards tight lower bounds for scheduling
  problems,'' in \emph{Algorithms -- ESA 2015}, ser. Lecture Notes in Computer
  Science, vol. 9294.\hskip 1em plus 0.5em minus 0.4em\relax Springer, 2015,
  pp. 118--129.

\bibitem{Beaumont20}
O.~Beaumont, L.-C. Canon, L.~Eyraud-Dubois, G.~Lucarelli, L.~Marchal,
  C.~Mommessin, B.~Simon, and D.~Trystram, ``Scheduling on two types of
  resources: a survey,'' \emph{ACM Computing Surveys}, vol.~53, no.~3, pp.
  56:1--56:36, 2021.

\bibitem{Beaumont18}
O.~Beaumont, L.~Eyraud-Dubois, and S.~Kumar, ``Fast approximation algorithms
  for task-based runtime systems,'' \emph{Concurrency and Computation: Practice
  and Experience}, vol.~30, no.~17, p. e4502, 2018.

\bibitem{Bleuse17}
R.~Bleuse, S.~Hunold, S.~Kedad-Sidhoum, F.~Monna, G.~Mouni\'{e}, and
  D.~Trystram, ``Scheduling independent moldable tasks on multi-cores with
  {GPUs},'' \emph{IEEE Transactions on Parallel and Distributed Systems},
  vol.~28, no.~9, pp. 2689--2702, 2017.

\bibitem{Bosilca13}
G.~Bosilca, A.~Bouteiller, A.~Danalis, M.~Faverge, T.~Herault, and J.~J.
  Dongarra, ``{PaRSEC}: Exploiting heterogeneity to enhance scalability,''
  \emph{Computing in Science \& Engineering}, vol.~15, no.~6, pp. 36--45, 2013.

\bibitem{Canon20}
L.-C. Canon, L.~Marchal, B.~Simon, and F.~Vivien, ``Online scheduling of task
  graphs on heterogeneous platforms,'' \emph{IEEE Transactions on Parallel and
  Distributed Systems}, vol.~31, no.~3, pp. 721--732, 2020.

\bibitem{Chen18}
C.-Y. Chen, ``An improved approximation for scheduling malleable tasks with
  precedence constraints via iterative method,'' \emph{IEEE Transactions on
  Parallel and Distributed Systems}, vol.~29, no.~9, pp. 1937--1946, 2018.

\bibitem{Chen26}
C.-Y. Chen, ``Speedup-aware rounding for scheduling malleable tasks with
  precedence constraints,'' arXiv:2611.15111v2, 2026.

\bibitem{Chen13}
C.-Y. Chen and C.-P. Chu, ``A 3.42-approximation algorithm for scheduling
  malleable tasks under precedence constraints,'' \emph{IEEE Transactions on
  Parallel and Distributed Systems}, vol.~24, no.~8, pp. 1479--1488, 2013.

\bibitem{Edler26}
B.~Edler, K.~Jansen, and F.~Ohnesorge, ``Contiguous monotone moldable job
  scheduling,'' arXiv:2611.32688, 2026.

\bibitem{EyraudDubois20}
L.~Eyraud-Dubois and S.~Kumar, ``Analysis of a list scheduling algorithm for
  task graphs on two types of resources,'' in \emph{Proceedings of the 2020
  IEEE International Parallel and Distributed Processing Symposium
  (IPDPS)}.\hskip 1em plus 0.5em minus 0.4em\relax IEEE, 2020, pp. 1041--1050.

\bibitem{Fagnon20}
V.~Fagnon, I.~Kacem, G.~Lucarelli, and B.~Simon, ``Scheduling on hybrid
  platforms: improved approximability window,'' in \emph{LATIN 2020:
  Theoretical Informatics}, ser. Lecture Notes in Computer Science, vol.
  12118.\hskip 1em plus 0.5em minus 0.4em\relax Springer, 2020, pp. 38--49.

\bibitem{Fagnon24}
V.~Fagnon, G.~Lucarelli, and C.~Rapine, ``Makespan minimization for scheduling
  on heterogeneous platforms with precedence constraints,'' in \emph{Euro-Par
  2024: Parallel Processing}, ser. Lecture Notes in Computer Science, vol.
  14801.\hskip 1em plus 0.5em minus 0.4em\relax Springer, 2024, pp. 343--356.

\bibitem{Germann24}
B.~S. Germann, K.~Jansen, F.~Ohnesorge, and M.~Tutas, ``3/2-dual approximation
  for {CPU/GPU} scheduling,'' in \emph{Proceedings of the 22nd International
  Symposium on Experimental Algorithms (SEA)}, ser. Leibniz International
  Proceedings in Informatics (LIPIcs), vol. 301.\hskip 1em plus 0.5em minus
  0.4em\relax Schloss Dagstuhl -- Leibniz-Zentrum f{\"u}r Informatik, 2024, pp.
  13:1--13:18.

\bibitem{Graham66}
R.~L. Graham, ``Bounds for certain multiprocessing anomalies,'' \emph{Bell
  System Technical Journal}, vol.~45, no.~9, pp. 1563--1581, 1966.

\bibitem{Graham69}
R.~L. Graham, ``Bounds on multiprocessing timing anomalies,'' \emph{SIAM
  Journal on Applied Mathematics}, vol.~17, no.~2, pp. 416--429, 1969.

\bibitem{Jaffe80}
J.~M. Jaffe, ``Bounds on the scheduling of typed task systems,'' \emph{SIAM
  Journal on Computing}, vol.~9, no.~3, pp. 541--551, 1980.

\bibitem{Jansen26}
K.~Jansen and F.~Ohnesorge, ``Below three: a 2.8027-approximation for moldable
  precedence scheduling,'' arXiv:2611.25953, 2026.

\bibitem{Jansen06}
K.~Jansen and H.~Zhang, ``An approximation algorithm for scheduling malleable
  tasks under general precedence constraints,'' \emph{ACM Transactions on
  Algorithms}, vol.~2, no.~3, pp. 416--434, 2006.

\bibitem{Jansen11}
K.~Jansen and H.~Zhang, ``Scheduling malleable tasks with precedence
  constraints,'' \emph{Journal of Computer and System Sciences}, vol.~78,
  no.~1, pp. 245--259, 2012.

\bibitem{Kedad15}
S.~Kedad-Sidhoum, F.~Monna, and D.~Trystram, ``Scheduling tasks with precedence
  constraints on hybrid multi-core machines,'' in \emph{Proceedings of the 2015
  IEEE International Parallel and Distributed Processing Symposium Workshop
  (IPDPSW)}.\hskip 1em plus 0.5em minus 0.4em\relax IEEE, 2015, pp. 27--33.

\bibitem{Lepere02b}
R.~Lep\`{e}re, D.~Trystram, and G.~J. Woeginger, ``Approximation algorithms for
  scheduling malleable tasks under precedence constraints,''
  \emph{International Journal of Foundations of Computer Science}, vol.~13,
  no.~4, pp. 613--627, 2002.

\bibitem{Lin92}
J.-H. Lin and J.~S. Vitter, ``$\epsilon$-approximations with minimum packing
  constraint violation,'' in \emph{Proceedings of the 24th Annual ACM Symposium
  on Theory of Computing (STOC)}.\hskip 1em plus 0.5em minus 0.4em\relax ACM,
  1992, pp. 771--782.

\bibitem{Perotin24jpdc}
L.~Perotin, S.~Kandaswamy, H.~Sun, and P.~Raghavan, ``Multi-resource scheduling
  of moldable workflows,'' \emph{Journal of Parallel and Distributed
  Computing}, vol. 184, p. 104792, 2024.

\bibitem{Perotin21}
L.~Perotin, H.~Sun, and P.~Raghavan, ``Multi-resource list scheduling of
  moldable parallel jobs under precedence constraints,'' in \emph{Proceedings
  of the 50th International Conference on Parallel Processing (ICPP)}.\hskip
  1em plus 0.5em minus 0.4em\relax ACM, 2021, doi:10.1145/3472456.3472487.

\bibitem{Radulescu01}
A.~R\u{a}dulescu and A.~J.~C. van Gemund, ``A low-cost approach towards mixed
  task and data parallel scheduling,'' in \emph{Proceedings of the
  International Conference on Parallel Processing (ICPP)}.\hskip 1em plus 0.5em
  minus 0.4em\relax IEEE, 2001, pp. 69--76.

\bibitem{Svensson11}
O.~Svensson, ``Hardness of precedence constrained scheduling on identical
  machines,'' \emph{SIAM Journal on Computing}, vol.~40, no.~5, pp. 1258--1274,
  2011.

\bibitem{Topcuoglu02}
H.~Topcuoglu, S.~Hariri, and M.-Y. Wu, ``Performance-effective and
  low-complexity task scheduling for heterogeneous computing,'' \emph{IEEE
  Transactions on Parallel and Distributed Systems}, vol.~13, no.~3, pp.
  260--274, 2002.

\end{thebibliography}

\end{document}